\documentclass[12pt]{article}
\usepackage{authblk}
\usepackage{amsmath,amssymb,mathtools,amsthm}
\usepackage{pifont,graphicx,float}
\usepackage[section]{placeins}
\usepackage{caption,subcaption,array,booktabs,multirow}
\usepackage[ruled,linesnumbered,vlined]{algorithm2e}
\usepackage{enumitem,xcolor,natbib}
\usepackage[shrink=25]{microtype}
\usepackage{xurl}
\usepackage{hyperref}
\hypersetup{
  pdftitle={Equivalence Testing of Regional Conditional Average Treatment Effects in Multi-Regional Clinical Trials},
  pdfauthor={Kunhai Qing, Huijuan Ma, and Yong Zhou},
  colorlinks=true, citecolor=blue, linkcolor=blue, urlcolor=black,
  bookmarksnumbered=true, bookmarksopen=true, breaklinks=true, pdfstartview=FitH
}

\renewcommand{\baselinestretch}{1.5}
\allowdisplaybreaks[1]

\newtheorem{theorem}{Theorem}
\newtheorem{lemma}{Lemma}
\newtheorem{remark}{Remark}
\newtheorem{assumption}{Assumption}
\newcommand{\1}{\mathbf{1}}
\newcommand{\E}{\mathrm{E}}
\newcommand{\var}{\mbox{\rm var}}

\title{Equivalence Testing of Regional Conditional Average Treatment Effects in Multi-Regional Clinical Trials}
\author[1]{Kunhai Qing}
\author[1,2,*]{Huijuan Ma}
\author[1,2]{Yong Zhou}
\newcommand{\correspondingauthornote}{%
  \begingroup
  \renewcommand{\thefootnote}{\fnsymbol{footnote}}%
  \begin{NoHyper}\footnotetext[1]{Corresponding author. Email: hjma@fem.ecnu.edu.cn}\end{NoHyper}%
  \endgroup}
\affil[1]{School of Statistics, East China Normal University, Shanghai, China}
\affil[2]{Key Laboratory of Advanced Theory and Application in Statistics and Data Science-MOE, Academy of Statistics and Interdisciplinary Sciences, East China Normal University, Shanghai, China}

\date{}

\begin{document}
\makeatletter
\let\SIauthors\@author
\let\SIpaperTitle\@title
\makeatother
\maketitle
\correspondingauthornote
\vspace{-2em}
\begingroup
\renewcommand{\baselinestretch}{1.15}\selectfont
\begin{abstract}
In a multi-regional clinical trial, evidence of the consistency/exchangeability of treatment effects across regions can support regulatory approval of the treatment.
Most approaches assess consistency by comparing marginal effects across regions, yet identical regional effects could mask differences in conditional treatment effects.
To assess whether patients with the same baseline characteristics can expect same/similar benefits across regions, we propose an equivalence test for the conditional average treatment effect (CATE) curves of any two regions.
To construct such a test, we measure the distance between the curves by their integrated root mean squared difference.
The null hypothesis states that this distance is greater than or equal to a clinical margin.
We use double/debiased machine learning to construct pseudo-outcomes whose conditional mean equals the CATE, regress them on a set of basis functions, and calculate the empirical distance estimator.
If the basis functions correctly specify both curves, the distance estimator is consistent and asymptotically normal when the distance between these two CATE curves is positive.
Simulations show our test maintains sizes close to the nominal level at the equivalence boundary, and its power increases as regional sample sizes increase or the distance between the CATE curves decreases.
As illustrated by a real-data example, our method also allows investigators to assess the sensitivity of regional exchangeability by identifying the smallest margin yielding a significant $p$-value.
\end{abstract}

 \par
\endgroup

\section{Introduction}\label{sec:intro}
Regional regulators assessing a multi-regional clinical trial (MRCT) need to know whether patients in their region can expect the treatment benefit seen in the trial as a whole.
In its E17 guideline, \textit{General Principles for Planning and Design of Multi-regional Clinical Trials}, the International Council for Harmonisation of Technical Requirements for Pharmaceuticals for Human Use (ICH) recommends planning an assessment of regional consistency \citep{ich2017e17}.
Common approaches are based on comparing marginal average treatment effects (ATEs) across regions or evaluating how much of the overall effect a particular region retains \citep{quan2014consistency,wu2020regional,li2024regional}.
The latter criterion has also been used to plan regional enrollment \citep{uesaka2009allocation,ko2010samplesize,ikeda2010sample}.
However, these averages depend on whom each region enrolls.
For example, if patients with severe disease benefit more from treatment, a region enrolling more such patients can have a larger average effect even when the benefit at each level of disease severity is the same across regions \citep[Figure~2a]{ich2017e17}.
Moreover, two regions may have the same ATE while patients with mild disease benefit more in one region and those with severe disease benefit more in the other.
Therefore, in this paper, we focus on the regional conditional average treatment effect (CATE), the mean treatment--control contrast at a given baseline profile in a given region.
Our question is how closely two regional curves agree over the baseline profiles of the patients in a specified population.
Assessing whether regions share a common (or similar) CATE curve provides another way to evaluate the consistency of treatment effects across regions.

The assumption of a common CATE curve across regions is closely related to two forms of exchangeability considered in the transfer learning literature \citep{Dahabreh2020Extending,dahabreh2023efficient}.
The first form, arm-specific exchangeability, requires the mean outcome under each treatment assignment to be the same across regions for patients with the same baseline characteristics \citep{Dahabreh2019Generalizing,rudolph2017robust}.
These two arm-specific assumptions can be assessed separately in the two arms using an ANCOVA model or a test of conditional mean independence such as the projected covariance measure \citep{lundborg2024projected}.
The second form, CATE-based exchangeability, requires the treatment--control difference in mean outcomes to be the same across regions at each baseline profile.
Patients in one region may have poorer outcomes under both assignments and still derive the same benefit if the two arm means differ across regions by the same amount.
\citet{hussain2023falsification} compare conditional treatment contrasts from a randomized trial and an observational study, and \citet{armendariz2026testing} test directly whether CATEs are equal across studies or countries.

Whether they compare arm-specific conditional means or CATE curves, these tests take exact equality across studies (or regions in our setting) as their null hypothesis.
In a formal test, rejecting the null hypothesis at the significance level provides evidence for the alternative \citep{neyman1933efficient}.
In an MRCT, we seek to establish regional consistency, but failure to reject equality does not rule out clinically important differences in treatment effects \citep{hauck1986negative,schuirmann1987equivalence,berger1996}.
Our equivalence test therefore takes regional inconsistency (a distance between the CATE curves at or above a clinical margin) as its null hypothesis so that rejection provides evidence of consistency \citep{dette2001nonparametric,dette2018,dette2025}.

Developing an equivalence test for regional CATE curves poses one challenge that earlier tests for regression curves equivalence do not directly address \citep{dette2001nonparametric,dette2018,dette2025}.
In current setting, the individual treatment effect, whose conditional mean equals the CATE, is unobserved because each patient contributes an outcome under only one treatment assignment \citep{rubin1974estimating,holland1986statistics}.
Following \citet{semenova2021}, we address this challenge by constructing a pseudo-outcome for each patient.
Using double/debiased machine learning (DML), we center each patient's observed outcome using a prediction fitted from other patients in the same region \citep{chernozhukov2018dml}.
Then we divide the residual by the known probability of the assigned arm and multiply the result by $+1$ for treatment or $-1$ for control.
Under randomization, the mean of the resulting pseudo-outcome conditional on region and baseline covariates equals the regional CATE \citep{tian2014simple,powers2018methods,asiaee2026cmo}.

Within each region, we regress the pseudo-outcomes on a set of basis functions of the baseline covariates using ordinary least squares (OLS) to estimate the regional CATE curve \citep{semenova2021}.
We use the fitted curves to estimate the $L_2$ distance $d$ between the two regional CATE curves over a specified population.
A natural choice of the population is the pooled distribution of baseline characteristics in the two regions, and if regional regulators are interested in the treatment effect for their own patients, the target region can be used as the population.
To estimate $d$, we integrate the squared difference between the fitted CATE curves over the empirical population distribution of baseline characteristics and take the square root.
If the basis functions correctly specify both curves, the distance estimator is consistent and asymptotically normal when the distance between these two CATE curves is positive.

Based on the asymptotically normal distribution, we could test $H_0:d\ge d_0$ against $H_1:d<d_0$ for a clinical margin $d_0$.
Under the regularity conditions, the test attains its nominal level asymptotically at the equivalence boundary ($d=d_0$) and has power tending to one for any $d<d_0$.
In addition to providing a binary decision on regional exchangeability, our method allows investigators to perform a sensitivity analysis by varying the equivalence margin $d_0$ and identifying the smallest margin examined at which the $p$-value is not larger than the significance level $\alpha$.

The rest of this paper is organized as follows.
In Section~\ref{sec:method}, we define the arm-specific and CATE-based exchangeabilities and propose a CATE equivalence test.
In Section~\ref{sec:simu}, we compare the proposed equivalence test with equality-based methods.
In Section~\ref{sec:real}, we analyze data from Postpartum Haemorrhage (PPH) Study A to compare the CATE curves for additional blood loss between Ecuador and Egypt and between Vietnam and Egypt.
Section~\ref{sec:disc} gives a brief discussion.
The Supporting Information provides the technical proofs.

\section{Regional exchangeabilities and equivalence testing}\label{sec:method}
Consider an MRCT conducted in $K$ regions, with continuous outcome $Y$, baseline covariates $X$, treatment indicator $T\in\{0,1\}$, and region indicator $R\in\{1,\ldots,K\}$.
Here $T=1$ denotes treatment and $T=0$ denotes control.
The observed sample is $\mathcal O=\{(y_i,x_i,t_i,r_i):i=1,\ldots,n\}$.
For region $k$, let $n_k=\sum_{\ell=1}^n I(r_\ell=k)$, where $I(\cdot)$ denotes the indicator function.
Reindexing participants within region $k$ by $i=1,\ldots,n_k$, we write the regional sample as
$\mathcal O_k
 =\{(y_\ell,x_\ell,t_\ell,r_\ell):1\le\ell\le n,\ r_\ell=k\}
 =\{(y_{k,i},x_{k,i},t_{k,i},k):1\le i\le n_k\}$.
Let $\E_k$ denote expectation conditional on $R=k$.
For $t\in\{0,1\}$, let $Y(t)$ be the potential outcome under treatment assignment $T=t$.
To identify each region's conditional mean potential outcome from the observed mean in the corresponding treatment arm, we assume the following consistency and strong ignorability of treatment assignment given $X$ and $R$ throughout this paper \citep{rosenbaum1983central,hernan2020whatif}.
\begin{assumption}[Consistency]\label{ass:consistency}
 $Y = TY(1) + (1-T)Y(0)$ for observations in $\mathcal{O}$.
\end{assumption}
\begin{assumption}[Strong Ignorability]\label{ass:strong-ignorability}
  \begin{enumerate}
      \item[(i)] Unconfoundedness: $(Y(1), Y(0)) \perp \!\!\! \perp T \mid X, R$;
      \item[(ii)] Overlap: Let $p_k(x)=\Pr(T=1\mid X=x,R=k)$ denote the treatment assignment probability in region $k$.
      For each region $k=1,\ldots,K$, $0<p_k(x)<1$ for $P_{X\mid R=k}$-almost every $x$, where $P_{X\mid R=k}$ denotes the conditional distribution of $X$ given $R=k$.
  \end{enumerate}
\end{assumption}
Write the potential outcomes in terms of a baseline regression and a treatment contrast \citep{zhao2022selective,hahn2020bayesian},
\begin{equation}\label{eq:saturated-model}
  Y(t)=\eta_R(X)+t\Delta_R(X)+\varepsilon(t),
  \qquad \E\{\varepsilon(t)\mid X,R\}=0.
\end{equation}
For region $k$, the baseline outcome regression is $\eta_k(x)=\E_k\{Y(0)\mid X=x\}$ and the CATE is $\Delta_k(x)=\E_k\{Y(1)-Y(0)\mid X=x\}$.
Thus, with binary treatment, model~\eqref{eq:saturated-model} is saturated since any pair of control and treated conditional means of potential outcomes at $(X,R)$ can be written as $\eta_R(X)$ and $\eta_R(X)+\Delta_R(X)$.

\subsection{Exchangeabilities of arm-specific outcome means}
Let $r$ be the target region and $m\in\{1,\ldots,K\}\setminus\{r\}$ index a remaining region.
Under model~\eqref{eq:saturated-model}, the two arm-specific mean exchangeability assumptions can therefore be written as follows.

\begin{assumption}[Mean exchangeability for the control arm]\label{ass:mean-exchangeability-y0}
  \begin{align*}
  \E\{Y(0)\mid X, R=r\} &= \E\{Y(0)\mid X, R=m\},\quad \forall m\neq r, \\
  \text{or } \eta_r(X) &= \eta_m(X),\quad \forall m\neq r.
  \end{align*}
\end{assumption}
\begin{assumption}[Mean exchangeability for the treated arm]\label{ass:mean-exchangeability-y1}
  \begin{align*}
    \E\{Y(1)\mid X, R=r\} &= \E\{Y(1)\mid X, R=m\},\quad \forall m\neq r, \\
    \text{or } \eta_r(X) + \Delta_r(X) &= \eta_m(X) + \Delta_m(X),\quad \forall m\neq r.
  \end{align*}
\end{assumption}

When regions use the same placebo and measure the outcome in the same way, patients with comparable baseline prognostic factors may have similar mean outcomes under control \citep{ich2017e17,li2023improving}.
In an MRCT, a common protocol for delivering the active treatment also makes exchangeability of the treated mean plausible when the relevant prognostic factors and treatment-effect modifiers are comparable across regions \citep{ich2017e17}.
Nevertheless, regional differences in unmeasured prognostic factors may shift conditional mean outcomes.
For example, at the same measured $X$, one region may have poorer outcomes under control because of an unmeasured biomarker.
Thus, although there are reasons to believe that these assumptions hold, it remains useful to assess their observed-data implications using statistical methods.
For each remaining region $m\ne r$, these two assumptions have the observed-data implications
\begin{equation}\label{eq:equality-null}
 H_{0}^{(t)}:\E(Y\mid X,T=t,R=r)=\E(Y\mid X,T=t,R=m),
 \qquad t\in\{0,1\}.
\end{equation}
These require two separate checks, one using $\mathcal O_r^{(0)}\cup\mathcal O_m^{(0)}$ and one using $\mathcal O_r^{(1)}\cup\mathcal O_m^{(1)}$, where $\mathcal O_k^{(t)}=\{(y_{k,i},x_{k,i},t_{k,i},k):t_{k,i}=t,\ i=1,\ldots,n_k\}$.
For illustration, we begin with an arm-specific ANCOVA model that provides a simple model-based diagnostic for assessing Assumption~\ref{ass:mean-exchangeability-y0} or~\ref{ass:mean-exchangeability-y1}.
Set the ANCOVA model as
\begin{equation}\label{eq:ancova-model}
 \E(Y\mid X,T=t,R)
 =\beta_{0,t}+\beta_{X,t}^{\top}X
  +I(R=r)(\beta_{R,t}+\beta_{R\times X,t}^{\top}X),
 t\in\{0,1\}, R\in\{r,m\}.
\end{equation}
Under this specification, the two arm-specific checks test
\begin{equation}\label{eq:ancova-null}
 H_{0,\mathrm{ANCOVA}}^{(t)}:\ \beta_{R,t}=0,\quad\beta_{R\times X,t}=0,\qquad t\in\{0,1\}.
\end{equation}
An $F$ test is available for each arm under correct specification of the conditional mean and the usual linear-model error assumptions.
If both arm-specific $p$-values exceed the significance level $\alpha$, the two regions are regarded as exchangeable under this nonrejection rule.
However, the linearity assumption of the ANCOVA model may be too restrictive, potentially affecting the performance of tests.

When a linear baseline is too restrictive, the arm-specific equality null~\eqref{eq:equality-null} can be assessed with a test of conditional mean independence \citep{bierens1982consistent,lavergne2000nonparametric,cai2025test}.
To make it more intuitive, write the null~\eqref{eq:equality-null} as $\E(Y\mid X,T=t,R)=\E(Y\mid X,T=t),R\in\{r,m\}$.
Under this null, omitting the region indicator $R$ from the arm-specific regression leaves the conditional mean at a given $X$ unchanged.
Thus \citet{fan1996consistent} call this an omitted variables test, also known in econometrics as a test of covariate significance \citep{delgado2001significance,lavergne2015significance}.
Most papers begin with subtracting the pooled mean at the patient's baseline profile, $\E(Y\mid X,T=t)$, from the observed outcome $Y$ \citep{jin2018testing,zhou2024significance}.
Then the equality null~\eqref{eq:equality-null} holds if and only if the resulting residual has mean zero given both $X$ and $R$, $\E\{Y-\E(Y\mid X,T=t)\mid X,T=t,R\}=0$.
For example, the recently proposed projected covariance measure (PCM) of \citet{lundborg2024projected} uses half the patients in each arm to learn a function of $(X,R)$ that predicts regional differences in the conditional mean outcome.
On the held-out half, PCM regresses both $Y$ and this function on $X$ and rejects the null~\eqref{eq:equality-null} when the standardized mean of the paired residual products is sufficiently large.

In our MRCT setting, ANCOVA models~\eqref{eq:ancova-model} and their corresponding null~\eqref{eq:ancova-null} might be easier to interpret.
However, as pointed out before, an obvious disadvantage is that misspecifying $\eta_k(x)$ and $\Delta_k(x)$ could deflate the probability of not rejecting true equality.
Moreover, replacing ANCOVA with a flexible test of conditional mean independence, as listed before, still makes assessing both Assumptions~\ref{ass:mean-exchangeability-y0} and~\ref{ass:mean-exchangeability-y1} depend on the strategy of \emph{nonrejection of equality} in both arms.
For the purpose of establishing regional exchangeability, nonrejection of equality is insufficient \citep{berger1996}.
A formal hypothesis test supports the alternative when the data lead to rejection of the null at the significance level \citep{neyman1933efficient}.
This leads us to the concept of \emph{equivalence testing} \citep{dette2001nonparametric,dette2018,dette2025}, which establishes equivalence by rejecting the null that a measure of difference (or dissimilarity) is at least a margin in favor of the alternative that the measure is smaller.
This shall provide formal hypothesis-test-based evidence for regional consistency/exchangeability.

To avoid having to perform an equality or equivalence test twice (once in the treatment arm and once in the control arm), we consider a single exchangeability assumption for the CATEs in Section~\ref{subsec:exchangeability-cates} before formulating the equivalence test.
Then in Section~\ref{sec:regional-equivalence}, we formalize the equivalence test of the exchangeability for the CATEs.

\subsection{Exchangeability for the CATEs}\label{subsec:exchangeability-cates}
In this section, we focus on a single assumption that the CATEs are shared across regions, instead of the two arm-specific mean exchangeability assumptions.
Below is the CATE-based exchangeability assumption, which is obviously implied by Assumptions~\ref{ass:mean-exchangeability-y0} and~\ref{ass:mean-exchangeability-y1} together.

\begin{assumption}[Exchangeability for the CATEs]\label{ass:mean-cate}
  \begin{align*}
  \E\{Y(1) - Y(0)\mid X, R=r\} &= \E\{Y(1) - Y(0)\mid X, R=m\},\quad \forall m\neq r, \\
  \text{or } \Delta_r(X) &= \Delta_m(X),\quad \forall m\neq r.
  \end{align*}
\end{assumption}

Assumption~\ref{ass:mean-cate} requires the equality of the CATEs, while it allows the baseline regressions $\eta_k(X)$ to differ across regions as region-specific nuisance functions.
Comparing regional CATE curves asks whether the expected benefit of treatment is similar across regions for patients with the same baseline profile.
This is closely related to evaluating the consistency of treatment effects across regions, as recommended by the ICH E17 guidance \citep{ich2017e17}.
Most popular approaches to assessing consistency compare marginal regional treatment effects \citep{uesaka2009allocation,ko2010samplesize,quan2014consistency}.
For example, Japan's Ministry of Health, Labour and Welfare (MHLW) describes a sample size determination method based on the probability that the ratio of the estimated treatment effect in Japanese participants to that in the full trial exceeds a prespecified threshold \citep{mhlw2007global}.
However, similar marginal effects across regions may mask differences in conditional treatment effects.
To see this, express the regional ATE as \(\tau_k=\E_k\{\Delta_k(X)\}\), where the expectation is taken over the distribution of \(X\) in region \(k\).
Thus a shift in the distribution of baseline characteristics that modify treatment effects can still produce different regional ATEs even when the CATE curves agree.
Regional ATEs alone cannot tell us whether a gap between them reflects different distributions of baseline effect modifiers, different CATE curves, or both.

A region could have a near-zero (or even negative, assuming that positive treatment effects indicate benefit) ATE if patients who benefit most are less common there.
Then the estimated regional effect may be statistically non-significant and might not exceed a pre-specified threshold of the overall estimated effect.
Comparing CATE curves can thus help regulators interpret that finding for patients with a particular baseline characteristic, such as disease severity.
For example, in the Platelet Inhibition and Patient Outcomes (PLATO) trial, ticagrelor reduced the 12-month risk of cardiovascular death, myocardial infarction, or stroke compared with clopidogrel in the full trial \citep{Wallentin2009Ticagrelor}.
For North America, the United States Food and Drug Administration (FDA) reported a hazard ratio of 1.25, with the point estimate favoring clopidogrel \citep{fda2013brilinta}.
A follow-up analysis found that 53.6\% of United States participants took a median maintenance aspirin dose of at least 300~mg/day, compared with 1.7\% elsewhere \citep{mahaffey2011plato}.
The investigators identified this difference in prescribing after randomization as a possible explanation and acknowledged that the regional finding could also have arisen by chance.

Similarly, write the corresponding null of Assumption~\ref{ass:mean-cate} for two regions as
\begin{equation}\label{eq:cate-equality-null}
  H_{0}^{\Delta}:\quad \Delta_r(X)=\Delta_m(X).
\end{equation}
Rejection of the null~\eqref{eq:cate-equality-null} could provide evidence that the treatment effects differ on a set of baseline profiles with positive probability.
The method in a recent study by \citet{armendariz2026testing} could be directly applied to test whether CATEs agree across studies at the same baseline covariate values.
Although this method avoids having to implement equality tests twice, it still uses nonrejection of equality to establish regional exchangeability, which is insufficient as discussed before.
And its $p$-value measures evidence against exact equality without reference to a clinical margin.

\subsection{Equivalence test for two regional CATE curves}\label{sec:regional-equivalence}
We quantify departures from the exact equality in Assumption~\ref{ass:mean-cate} through the population root-mean-square (RMS) difference between two regional CATE curves.
Fix the target region $r$ and a remaining region $m\ne r$.
Let $k\in\{r,m\}$ index the two regions in this comparison.
As $n_r\to\infty$ and $n_m\to\infty$, assume that the proportion of participants from each region satisfies $n_k/(n_r+n_m)\to\lambda_k$ with $0<\lambda_k<1$.
We assume the two regions have a common compact covariate support, a plausible assumption given the common inclusion and exclusion criteria used across regions in an MRCT, and then define $Q = \lambda_r P_{X\mid R=r} + \lambda_m P_{X\mid R=m}$.
The distance is
\begin{equation*}
 d=\left\{\E_Q\!\left[\big\{\Delta_m(X)-\Delta_r(X)\big\}^2\right]\right\}^{1/2}.
\end{equation*}
A constant difference $a$ between the two curves gives $d=|a|$, and differences of opposite signs contribute through their squares.
Under Assumption~\ref{ass:mean-cate}, the two regional CATE curves agree and $d=0$.
Choose a clinically acceptable equivalence margin $d_0>0$ on the treatment-effect scale.
The equivalence hypotheses are
\begin{equation}\label{eq:pop-equivalence}
 H_0:d\ge d_0 \qquad\text{versus}\qquad H_1:d<d_0 .
\end{equation}
Rejecting the null~\eqref{eq:pop-equivalence} provides evidence that the RMS difference in treatment benefit is below $d_0$.

Under randomization, the arm means are $m_{k,t}(x)=\E_k(Y\mid T=t,X=x)=\E_k\{Y(t)\mid X=x\}$.
Indeed, we have $m_{k,0}(x)=\eta_k(x)$ and $m_{k,1}(x)=\eta_k(x)+\Delta_k(x)$.
We estimate each regional CATE curve using DML following \citet{semenova2021}.
We construct a cross-fitted pseudo-outcome for each participant and then regress these pseudo-outcomes on a fixed-dimensional basis of the baseline characteristics for each region.
Following \citet{asiaee2026cmo}, we define
\begin{equation}\label{eq:pair-c-signal}
 \begin{aligned}
 c_k(x)&=\{1-p_k(x)\}m_{k,1}(x)+p_k(x)m_{k,0}(x),\\
 \Gamma_k(c_k)(x)&=\frac{T-p_k(x)}{p_k(x)\{1-p_k(x)\}}\{Y-c_k(x)\}.
 \end{aligned}
\end{equation}
It can be shown that $\Gamma_k(c_k)(x)$ is algebraically equivalent to the standard doubly robust pseudo-outcome for CATE estimation \citep{kennedy2023towards} and has a conditional mean equal to the regional CATE, with $c_k(x)$ chosen to minimize its conditional variance \citep{asiaee2026cmo}.
Let $\mathcal I_{k,j}$ contain the indices of participants in fold $j$ of region $k$.
Using both treatment arms outside $\mathcal I_{k,j}$, fit $\widehat m_{k,t}^{(-j)}(x)$, construct $\widehat c_k^{(-j)}(x) = \{1-p_k(x)\}\widehat m_{k,1}^{(-j)}(x)+p_k(x)\widehat m_{k,0}^{(-j)}(x)$, and evaluate it at the baseline characteristics of each held-out participant.

Let $b(x)$ be a vector of basis functions of fixed dimension, common to both regions, and assume $\Delta_k(x)=b(x)^\top\beta_k$.
For example, taking $b(x)=(1,x_1,x_2)^\top$ assumes a linear CATE model, $\Delta_k(x)=\beta_{k,0}+\beta_{k,1}x_1+\beta_{k,2}x_2$, with an intercept and slopes specific to each region.
Spline basis functions can also be used in $b(x)$ to allow for nonlinear CATE curves.
Write $p_{k,i}=p_k(x_{k,i})$ for the participant's known assignment probability.
For participant $i\in\mathcal I_{k,j}$, the held-out signal is
\begin{equation}\label{eq:pseudo-outcome}
 \widehat\phi_{k,i}=\Gamma_k(\widehat c_k^{(-j)})(x_{k,i})
 =\frac{t_{k,i}-p_{k,i}}{p_{k,i}(1-p_{k,i})}\{y_{k,i}-\widehat c_k^{(-j)}(x_{k,i})\}.
\end{equation}
Within each region $k$, regress the $n_k$ cross-fitted pseudo-outcomes $\widehat\phi_{k,i}$ on $b(x_{k,i})$ by OLS to obtain $\widehat\beta_k$.
Define
\begin{align}
 S_k&=\sum_{i=1}^{n_k} b(x_{k,i})b(x_{k,i})^\top,\qquad
 \widehat\beta_k=S_k^{-1}\sum_{i=1}^{n_k} b(x_{k,i})\widehat\phi_{k,i},\qquad
 \widehat v=\widehat\beta_m-\widehat\beta_r, \label{eq:pair-dml-fit}\\
 \widehat M&=\frac{1}{n_r+n_m}\sum_{k\in\{r,m\}}\sum_{i=1}^{n_k}b(x_{k,i})b(x_{k,i})^\top,\qquad
 \widehat d=(\widehat v^\top\widehat M\widehat v)^{1/2}. \label{eq:pair-emp-distance}
\end{align}
The population counterparts are $v=\beta_m-\beta_r$ and $M=\E_Q\{b(X)b(X)^\top\}$, so $d=(v^\top Mv)^{1/2}$.
\begin{remark}\label{rem:target-population}
  As discussed in the introduction, if regional regulators are more interested in the treatment effect for their own patients, they could choose $Q =P_{X\mid R=r}$ and calculate $\widehat M$ by $\widehat M=n_r^{-1}\sum_{i=1}^{n_r}b(x_{r,i})b(x_{r,i})^\top$.
  We shall illustrate the difference between the two choices in the real-data example of Section~\ref{sec:real}.
\end{remark}

The following theorem gives the consistency and limiting distribution of $\widehat d$.
Its proof can be found in the Supporting Information.
\begin{theorem}[Consistency and limiting distribution of the estimated CATE distance]\label{thm:eq-convergence}
Suppose the basis functions correctly specify each regional CATE and that Assumptions~\ref{ass:consistency} and~\ref{ass:strong-ignorability} and conditions (C1)--(C3) in the Supporting Information hold.
As $n_r,n_m\to\infty$, $\widehat d\xrightarrow{p} d$.
For $d>0$, $\sqrt{n_r+n_m}(\widehat d-d)\Rightarrow N(0,\sigma_d^2)$, where $\sigma_d^2$ is given in \eqref{eq:pair-distance-var} of the Supporting Information.
\end{theorem}

Computing $\widehat d$ requires estimating both regional CATE curves and the covariate moment matrix $M$.
A normal approximation under $H_0:d\ge d_0$ would require estimating the asymptotic variance of $\widehat d$, including the contributions from both the curve fits and $\widehat M$.
When regional samples are small, a normal critical value can yield an inflated type I error rate at the boundary $d=d_0$.
To improve calibration in small samples, we adapt the constrained bootstrap of \citet[Algorithm~1]{dette2018} and obtain the lower-tail critical value directly by varying the fitted curves and $\widehat M$ together in each draw.
To generate bootstrap draws under $H_0:d\ge d_0$, retain $\widehat v$ if its fitted distance $\widehat d$ is at least $d_0$.
If $\widehat d<d_0$, choose the coefficient difference on the boundary $(z^\top \widehat{M} z)^{1/2}=d_0$ that gives the smallest increase in the combined residual sum of squares.
In summary, we choose
\begin{equation}\label{eq:pop-center}
 \tilde v=
 \begin{cases}
 \widehat v,&\widehat d\ge d_0,\\
 \displaystyle\mathop{\rm argmin}_{z^\top\widehat M z=d_0^2}
       (z-\widehat v)^\top (S_r^{-1}+S_m^{-1})^{-1}(z-\widehat v),&\widehat d<d_0 ,
 \end{cases}
\end{equation}
as the initial coefficient difference before bootstrapping.
Then each bootstrap draw adds a random perturbation to the coefficient difference $\tilde v$.
This choice of $\tilde v$ ensures that the bootstrap starts from a fit satisfying $H_0:d\ge d_0$, since its distance is $\tilde d=(\tilde v^\top\widehat M\tilde v)^{1/2}=\max(\widehat d,d_0)\ge d_0$.

For each participant, save the coefficient contribution $S_k^{-1}b(x_{k,i})\{\widehat\phi_{k,i}-b(x_{k,i})^\top\widehat\beta_k\}$ from the unrestricted regression.
In each bootstrap replicate, independently draw one multiplier $e_{k,i}^\ast\sim{\rm Exp}(1)$ for each participant.
Divide each multiplier by the mean of the multipliers in that participant's region to obtain the weight $\omega_{k,i}^\ast=n_ke_{k,i}^\ast(\sum_{\ell=1}^{n_k}e_{k,\ell}^\ast)^{-1}$.
Use the weights to update the coefficient difference and the covariate moment matrix in each bootstrap replicate, which means
\begin{equation}\label{eq:population-bootstrap}
 \begin{aligned}
 v^\ast&=\tilde v+\sum_{i=1}^{n_m}(\omega_{m,i}^\ast-1)S_m^{-1}b(x_{m,i})
                   \{\widehat\phi_{m,i}-b(x_{m,i})^\top\widehat\beta_m\}\\
       &\phantom{=\tilde v}{}-\sum_{i=1}^{n_r}(\omega_{r,i}^\ast-1)S_r^{-1}b(x_{r,i})
                   \{\widehat\phi_{r,i}-b(x_{r,i})^\top\widehat\beta_r\},\\
 M^\ast&=\frac{1}{n_r+n_m}\sum_{k\in\{r,m\}}\sum_{i=1}^{n_k}\omega_{k,i}^\ast b(x_{k,i})b(x_{k,i})^\top,\qquad
 d^\ast=\bigl\{(v^\ast)^\top M^\ast v^\ast\bigr\}^{1/2}.
 \end{aligned}
\end{equation}
Let $\widehat q_{\alpha,B}$ be the $\lfloor\alpha B\rfloor$th smallest distance among $B$ independent bootstrap replicates.
If $\widehat d<\widehat q_{\alpha,B}$, reject $H_0:d\ge d_0$ and declare the two regional CATE curves equivalent within $d_0$.
Algorithm~\ref{alg:pair-dml} summarizes the test with an additional step to reduce sensitivity to the random split.
Within each region, we repeat $J$-fold cross-fitting $L$ times and average each participant's $L$ held-out predictions of $c_k$ before computing the pseudo-outcome in \eqref{eq:pseudo-outcome}.

\begin{algorithm}[htbp]
% \small
\caption{Constrained bootstrap for testing the equivalence hypotheses~\eqref{eq:pop-equivalence}}\label{alg:pair-dml}
\KwIn{$\mathcal O_r$, $\mathcal O_m$, $p_r(x)$, $p_m(x)$, $b(x)$, $d_0>0$, significance level $0<\alpha<1/2$, $J$ folds, $L$ cross-fitting repetitions and $B$ bootstrap replicates.}
\ForEach{region $k\in\{r,m\}$}{
 \For{$\ell=1,\ldots,L$}{
  Randomly partition $\mathcal O_k$ into $J$ folds.
  For each fold $j$, fit $\widehat c_k^{(-j)}(x)$ on the other folds and save its prediction on fold $j$\;
 }
 Average each participant's $L$ held-out predictions and use that average in \eqref{eq:pseudo-outcome} to compute $\widehat\phi_{k,i}$\;
 Compute $S_k$ and $\widehat\beta_k$ by \eqref{eq:pair-dml-fit}, set $\widehat\Delta_k(x)=b(x)^\top\widehat\beta_k$, and save each participant's coefficient contribution $S_k^{-1}b(x_{k,i})\{\widehat\phi_{k,i}-b(x_{k,i})^\top\widehat\beta_k\}$\;
}
Set $\widehat v=\widehat\beta_m-\widehat\beta_r$ and compute $\widehat M$ and $\widehat d$ by \eqref{eq:pair-emp-distance}\;
Obtain the starting coefficient difference $\tilde v$ from \eqref{eq:pop-center}\;
\For{$b=1,\ldots,B$}{
 Draw the exponential multipliers and divide each by its regional mean.
 Compute $d^{*(b)}$ by \eqref{eq:population-bootstrap}\;
}
Let $\widehat q_{\alpha,B}$ be the $\lfloor\alpha B\rfloor$th smallest bootstrap distance\;
\KwOut{Declare equivalence within $d_0$ if $\widehat d<\widehat q_{\alpha,B}$.}
\end{algorithm}

The following theorem shows that the bootstrap test in Algorithm~\ref{alg:pair-dml} has pointwise asymptotic level $\alpha$ and is consistent against fixed alternatives as $n_r,n_m,B\to\infty$.
Its proof can be found in the Supporting Information.
\begin{theorem}[Validity of the constrained bootstrap equivalence test]\label{thm:eq-bootstrap}
Under the conditions of Theorem~\ref{thm:eq-convergence}, fix $d_0>0$ and $0<\alpha<1/2$.
The rejection probability of Algorithm~\ref{alg:pair-dml} satisfies
\[
 \lim_{n_r,n_m,B\to\infty}\Pr(\widehat d<\widehat q_{\alpha,B})=
 \begin{cases}
 0,&d>d_0,\\
 \alpha,&d=d_0,\\
 1,&d<d_0 .
 \end{cases}
\]
\end{theorem}
Theorem~\ref{thm:eq-bootstrap} shows that the rejection probability of the proposed test tends to zero for any fixed $d>d_0$ and approaches the nominal level $\alpha$ at the equivalence boundary $d=d_0$.
Moreover, the power of the proposed test approaches one when the distance is strictly smaller than the clinical margin $d_0$.

\section{Simulation study}\label{sec:simu}
In this section, we conduct simulation studies to evaluate the performance of the proposed equivalence test.
We consider Algorithm~\ref{alg:pair-dml} with linear basis functions, and compare it with three methods that test the regional equality null~\eqref{eq:equality-null} or~\eqref{eq:cate-equality-null}.
The first method is that of \citet{armendariz2026testing} (denoted by CATEHet), which tests the regional CATE equality null~\eqref{eq:cate-equality-null} directly, while the other two are ANCOVA and PCM \citep{lundborg2024projected}, which test the regional conditional mean equality null~\eqref{eq:equality-null} separately in the treatment and control arms.
They serve as the benchmarks of equality tests.

Throughout the simulation, the \emph{exchangeability declaration rate} is the (empirical) probability that a method declares the two regions exchangeable.
Algorithm~\ref{alg:pair-dml} declares the regional CATE curves equivalent within $d_0$ when it rejects $H_0\colon d\geq d_0$ at the 0.05 level.
For comparison, we count a pair of regions as exchangeable when CATEHet does not reject its null of exact CATE equality at the 0.05 level.
For ANCOVA and PCM, our comparison rule counts a pair of regions when neither arm-specific test rejects equality.

\subsection{Design}
We set the regional sample sizes as $(n_r,n_m)=(100,200)$ or $(200,400)$.
To mimic a trial with balanced randomization within regions, we randomly assign exactly half the participants in each region to treatment and the other half to control, giving $p_k(x)=1/2$ for every covariate profile.
In both regions, we generate independent $U_1\sim\mathrm{Beta}(4,2)$ and $U_2,U_3\sim\mathrm{Beta}(2,2)$, and set $X_j=6U_j-3, j=1,2,3$.
The two regions therefore have a bounded support of $[-3,3]^3$.
For a participant in region $k$, we generate the outcome as
\[
  Y=\eta_k(X)+T\Delta_k(X)+\varepsilon,\qquad
  \eta_k(x)=\sum_{j=1}^3 g_k(x_j),\qquad \varepsilon\sim N(0,1),
\]
with $\varepsilon$ independent of covariates, region and treatment.
We consider five baseline models.
The first four are common to both regions and use (i) a linear function $g_k(u)=u$, (ii) a quadratic function $g_k(u)=u^2$, (iii) a cubic function $g_k(u)=u^3$, or (iv) a sine function $g_k(u)=\sin(\pi u/3)$.
In setting (v), we use a shifted linear function $g_k(u)=u+I(k=m)$ for $k\in\{r,m\}$, giving $\eta_k(x)=x_1+x_2+x_3+3I(k=m)$.

We set $\Delta_1(x)=5(x_1+x_2+x_3)$ and $\Delta_2(x)=\Delta_1(x)+\delta(x)$.
We choose the margin $d_0=1$ for this simulation and vary $d$ in $\{0,0.25,0.5,0.75,1,1.25\}$.
Here, $d=0$ corresponds to identical CATE curves and represents the strongest signal for equivalence, $d=1$ lies on the boundary of the null hypothesis and is used to assess the empirical size, and $d=1.25$ lies in the interior of the null hypothesis.
For each $d$, we consider two types of difference between CATE curves:
(i) the constant difference $\delta(x)=d$ gives a distance of $d$;
(ii) the slope difference $\delta(x)=d x_2/\sqrt{1.8}$ also gives a distance of $d$, since $\E_Q(X_2)=0$ and $\E_Q(X_2^2)=1.8$.

For the first four common baselines, the regional control means coincide and the regional treated means differ by $\delta(x)$.
In the fifth setting, the regional mean difference (region $m$ minus region $r$) is 3 in the control arm and $3+\delta(x)$ in the treatment arm.
Subtracting the two leaves $\delta(x)$.
Thus, when $\delta(x)=0$, the regions have identical CATEs, satisfying Assumption~\ref{ass:mean-cate}, while their conditional means in each arm violate Assumptions~\ref{ass:mean-exchangeability-y0} and~\ref{ass:mean-exchangeability-y1}.
Such a scenario provides a distinction between the arm-specific and CATE-based exchangeabilities.

\subsection{Competing methods}
We implement Algorithm~\ref{alg:pair-dml} with a generalized additive model (GAM) in each region to estimate $c_k(x)$ \citep{wood2017gam}, where each covariate enters the GAM through a thin-plate regression spline with penalty order 4 and basis dimension 8.
In the second stage, we regress the pseudo-outcomes in each region on the linear basis $b(x)=(1,x_1,x_2,x_3)^\top$.
We use ten repetitions of five-fold cross-fitting and 10,000 bootstrap replicates per trial for Algorithm~\ref{alg:pair-dml}.

We implement CATEHet using the \texttt{catehetDML()} function in the R package \texttt{causalweight} \citep{bodory2026causalweight} under its defaults except \texttt{trim=0}, since the regional covariate distributions are the same and treatment allocation is balanced.
For ANCOVA, we fit models~\eqref{eq:ancova-model} separately to each arm.
It should be noted that, in every scenario, $\Delta_k(X)$ is linear in the covariates, so the ANCOVA models allow the correct specification of the CATE function even when they misspecify the baseline.
For PCM, we analyze the raw outcomes separately within each arm, treating region as a binary variable and conditioning on $X=(X_1,X_2,X_3)^\top$.
We use \texttt{pcm()} from the R package \texttt{comets} \citep{kook2026comets} with its default single half-sample split and conditional variance estimation, while fitting the nuisance regressions with GAMs.

Finally, we generate 1,000 simulated trials for each sample-size design.

\subsection{Results}
Tables~\ref{tab:n1-100} and~\ref{tab:n1-200} present the exchangeability declaration rates for the smaller and larger sample sizes, respectively.
With identical CATE curves, the exchangeability declaration rates for Algorithm~\ref{alg:pair-dml} are above 80\% when $(n_r,n_m)=(100,200)$ and nearly 100\% when $(n_r,n_m)=(200,400)$.
At the equivalence boundary $d=d_0=1$, empirical sizes for Algorithm~\ref{alg:pair-dml} range from 4.3\% to 6.0\% across the two designs, compared with the nominal 5\% level.
Also, when $d=1.25>d_0=1$, the empirical rejection probabilities are nearly zero for Algorithm~\ref{alg:pair-dml}.
Moreover, as $d$ decreases from the margin $d_0=1$ to zero, our proposed method has increasing power to establish equivalence.
And doubling the regional sample sizes increases empirical power for Algorithm~\ref{alg:pair-dml} at every simulated distance below the equivalence margin.
This expected size and power pattern holds across the four common baseline models and the region-specific baseline model, for both constant and slope differences between the CATE curves.

By contrast, the simulations highlight four limitations of using ANCOVA and PCM to declare regional exchangeability.
First, when both arm-specific nulls hold and the two tests each have (asymptotic) size 5\%, the probability of declaring exchangeability approaches $(1-0.05)^2=90.25\%$.
Under the linear baseline, ANCOVA declares exchangeability in 92.5\% and 91.1\% of trials in Tables~\ref{tab:n1-100} and~\ref{tab:n1-200}, respectively, when $d=0$.
PCM also gives exchangeability declaration rates near 90\% under the linear, quadratic, and sine baselines when $d=0$, although its rates are lower under the cubic baseline.
Thus, even under exact equality in both arms, the probability of declaring exchangeability remains below 100\% no matter how large the regional sample sizes are.
Second, at the equivalence boundary $d=d_0=1$, the exchangeability declaration rates for ANCOVA and PCM vary widely around the nominal 5\% level.
For example, under a constant CATE difference in Table~\ref{tab:n1-200}, the ANCOVA exchangeability declaration rate ranges from 0\% under the linear baseline to 63.1\% under the cubic baseline.
This is because, for these two methods, the decision to declare exchangeability depends solely on the two arm-specific $p$-values, regardless of the clinical margin $d_0$.
Thus, when the regional CATE curves differ only slightly, either decision leaves open whether their distance is small enough to be clinically acceptable.
Third, for $0<d<d_0$, increasing the regional sample sizes generally reduces the exchangeability declaration rates for ANCOVA and PCM, while the power of Algorithm~\ref{alg:pair-dml} to establish equivalence increases.
For example, under the common linear baseline with a constant difference of $d=0.50$, doubling the sample sizes reduces the exchangeability declaration rate from 36.2\% to 6.9\% for ANCOVA and from 66.9\% to 36.5\% for PCM.
This is because the probability of declaring exchangeability is one minus the power of the joint equality test.
However, when the true CATE difference is clinically acceptable, larger samples should make it easier to establish equivalence.
Fourth, the shifted baseline illustrates a further limitation of using arm-specific tests to assess CATE exchangeability.
In Tables~\ref{tab:n1-100} and~\ref{tab:n1-200}, ANCOVA declares exchangeability in 0\% of trials in both designs when the two CATE curves are identical ($d=0$), and PCM does so in 0.2\% and 0\% of trials in the smaller and larger sample sizes, respectively.
Thus, a rule requiring equality in both arms can exclude regions with the same conditional treatment benefit solely because their baseline prognoses differ, while they actually share a common CATE curve.

When the regional CATE curves coincide, CATEHet gives similar exchangeability declaration rates under the common linear and shifted baselines.
Across the five baseline models, however, its exchangeability declaration rate under exact equality decreases from 88.1\%--94.1\% to 66.2\%--85.5\% as the regional sample sizes increase from $(100,200)$ to $(200,400)$.
CATEHet is also more sensitive to a constant difference than to a slope difference.
For example, under the common linear baseline with $(n_r,n_m)=(200,400)$ in Table~\ref{tab:n1-200}, the exchangeability declaration rate is 66.2\% at $d=0$.
As $d$ increases to the equivalence margin $d_0=1$, this rate falls to 39.8\% for a constant difference but rises to 70.9\% for a slope difference.

Overall, the proposed test maintains rejection probabilities close to the nominal level at the equivalence boundary, while its power increases as CATE differences decrease or regional sample sizes increase, consistently across the baseline models.
In contrast, equality-based approaches, which do not account for the clinical margin, can yield decreasing exchangeability declaration rates with larger samples and can exclude regions with identical CATE curves.
These results support formal equivalence testing for assessing regional CATE exchangeability within a clinical margin.

\section{Application to PPH Study A}\label{sec:real}
Oxytocin is a standard treatment for postpartum haemorrhage, but some women give birth in settings where the supplies or trained staff needed for an intravenous infusion are unavailable.
To evaluate an alternative for these settings, the investigators conducted a double-blind trial (PPH Study A) to determine whether misoprostol tablets given under the tongue are non-inferior to intravenous oxytocin in controlling bleeding \citep{winikoff2010ppha}.
A total of 978 women with postpartum haemorrhage after vaginal delivery were randomised to receive either sublingual misoprostol or intravenous oxytocin in Egypt, Vietnam, and Ecuador.
The response variable is the additional volume of blood lost between treatment initiation and cessation of active bleeding.
Thus the treatment effect is defined as the mean additional blood loss with misoprostol minus that with oxytocin, so a positive value favours oxytocin.
It is known that haemoglobin concentrations tend to rise with altitude, and in a secondary analysis including PPH Study A, \citet{anger2019bloodloss} adjusted haemoglobin measurements in Quito, Ecuador (2,850~m above sea level).
Based on these adjustments, we use the altitude-adjusted predelivery values as one of the covariates in the trial dataset \citep{winikoff2019pphdata}.
These values are unchanged in Egypt and Vietnam and 1.6~g/dL lower than the measured values in Ecuador.

Table~\ref{tab:ppha-cohort} summarizes the participant-level data, showing treatment arm sizes, baseline characteristics (age, adjusted haemoglobin, and blood loss at treatment initiation), and the unadjusted difference in
mean additional blood loss between the two arms for each country.
Mean additional blood loss was significantly lower with oxytocin than with misoprostol in Vietnam (by 87.0~mL) and Ecuador (by 88.4~mL).
In Egypt, the two arms had similar observed means, with a difference of 2.5~mL (95\% CI, $-16.7$ to 21.6).
Given the need for an alternative where intravenous oxytocin is difficult to administer, we thus assess whether the Egyptian CATE curve can be transported to Vietnam and Ecuador, where the marginal effects favour oxytocin.
That is, we compare Egypt (the remaining country $m$) with each target country $r$ (Vietnam or Ecuador), resulting in two pairs of comparisons.

Following \citet{armendariz2026testing}, for each pair of comparisons, we trim the data set to limit the influence of large inverse probability weights when a baseline profile is rare in one country.
We estimate the conditional probability of each of the four combinations of country (target or remaining) and treatment (treated or control), given maternal age, altitude-adjusted predelivery haemoglobin and blood loss at treatment initiation.
We retain a woman if all four estimated probabilities lie in $[0.05,0.95]$, which leaves 585 women for Egypt and Vietnam (363 and 222, respectively) and 548 women for Egypt and Ecuador (361 and 187, respectively).

Table~\ref{tab:ppha-tests} gives the $p$-values and exchangeability decisions for CATEHet, ANCOVA and PCM in both country comparisons.
CATEHet declares both pairs are exchangeable under the nonrejection rule in Section~\ref{sec:simu}.
ANCOVA detects country differences in both arms for both pairs and declares neither exchangeable.
PCM detects no country difference in either treatment arm for either pair and therefore declares both pairs exchangeable under the same nonrejection rule.

\begin{figure}[htbp]
\centering
\captionsetup{font={small,stretch=1},skip=5pt}
\captionsetup[subfigure]{position=top,font={small,stretch=1},justification=centering,skip=3pt}
\begin{subfigure}[t]{0.47\linewidth}
\centering
\caption{Vietnam--Egypt, pooled population}
\label{fig:ppha-vietnam-pooled}
\includegraphics[width=\linewidth]{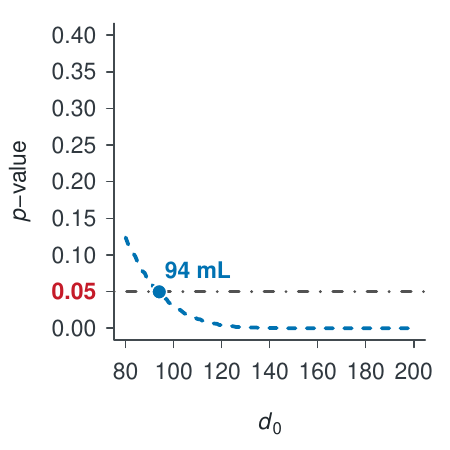}
\end{subfigure}\hfill
\begin{subfigure}[t]{0.47\linewidth}
\centering
\caption{Vietnam--Egypt, Vietnamese population}
\label{fig:ppha-vietnam-target}
\includegraphics[width=\linewidth]{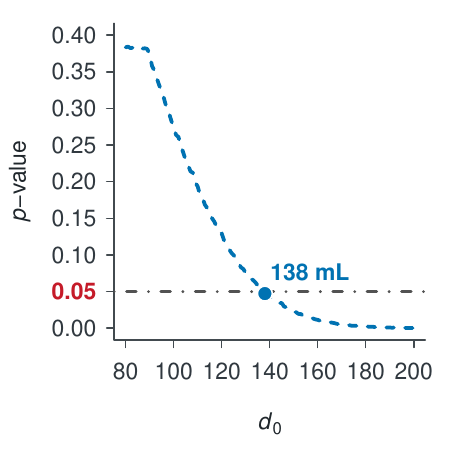}
\end{subfigure}

\smallskip
\begin{subfigure}[t]{0.47\linewidth}
\centering
\caption{Ecuador--Egypt, pooled population}
\label{fig:ppha-ecuador-pooled}
\includegraphics[width=\linewidth]{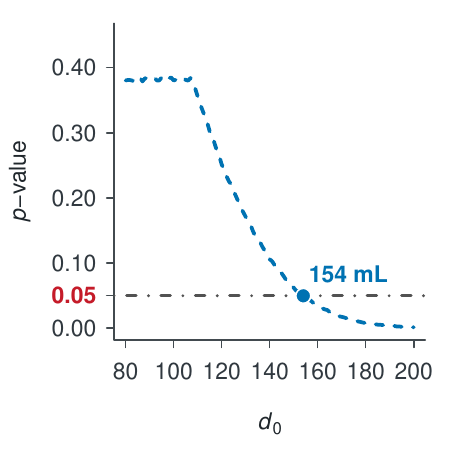}
\end{subfigure}\hfill
\begin{subfigure}[t]{0.47\linewidth}
\centering
\caption{Ecuador--Egypt, Ecuadorian population}
\label{fig:ppha-ecuador-target}
\includegraphics[width=\linewidth]{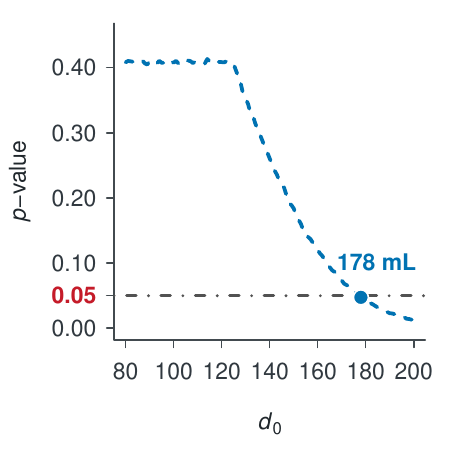}
\end{subfigure}
\caption{Equivalence-test $p$-values for the CATE curves in PPH Study A as a function of the margin $d_0$ (mL).
Circles mark the first margin at which Algorithm~\ref{alg:pair-dml} rejects $H_0\colon d\geq d_0$.}
\label{fig:ppha-margins}
\end{figure}

As in the simulations, we use a GAM with ten repetitions of five-fold cross-fitting to construct the pseudo-outcomes in Algorithm~\ref{alg:pair-dml}.
Additionally, for each trimmed pair, we evaluate the CATE distance under both the pooled covariate distribution and that of the target country alone, as described in Remark~\ref{rem:target-population}.
We explore margins from 80 to 200~mL in 1~mL increments using 50,000 bootstrap draws for each combination of country pair, margin, basis and population.
The resulting $p$-values are plotted in Figure~\ref{fig:ppha-margins} along with the smallest margin supporting equivalence.
With the linear basis, the smallest margin supporting equivalence at a significance level of 0.05 for Vietnam and Egypt is 94~mL in the pooled population and 138~mL in the Vietnamese population.
For Egypt and Ecuador, the corresponding smallest margins are 154 and 178~mL.
Recall that CATEHet gives a larger $p$-value for Vietnam and Egypt than for Ecuador and Egypt (0.633 versus 0.459), indicating less evidence against equality for the former pair, or, roughly speaking, more evidence for exchangeability.
Our method shows a similar pattern. The smallest margins between Vietnam and Egypt (94~mL for pooled population and 138~mL for Vietnamese population) are lower than those between Ecuador and Egypt (154~mL for pooled population and 178~mL for Ecuadorian population).

One may find several curves in Figure~\ref{fig:ppha-margins} are nearly flat at small margins.
For example, in Figure~\ref{fig:ppha-ecuador-pooled}, the $p$-value stays close to 0.38 as $d_0$ increases from 80 to 107~mL.
This plateau arises for the same reason as in the dose--response analysis of \citet[Figure~3]{dette2025}.
For every $d_0\leq\widehat d$ (here, $\widehat d=107.4$~mL), the unrestricted fit satisfies the null hypothesis, so Algorithm~\ref{alg:pair-dml} uses the same starting value $\tilde v=\widehat v$ in \eqref{eq:pop-center}.
The bootstrap distribution of $d^\ast$ therefore remains unchanged, and the small fluctuations in the $p$-values arise from drawing new multipliers at each margin.
Once $d_0$ exceeds $\widehat d$, the bootstrap starts from a fit constrained to have distance $d_0$, and the $p$-values tend to decrease.

\section{Discussion}\label{sec:disc}
In this article, we first introduced the arm-specific exchangeabilities and the CATE-based exchangeability for comparing treatment effects across regions in a multi-regional clinical trial.
The latter is more directly relevant when the clinical objective is to assess whether patients with the same baseline characteristics derive similar treatment benefit across regions.
To overcome the inherent limitation of equality tests, we propose an equivalence test based on the population $L_2$ distance between two regional CATE curves.
Rejecting the null hypothesis that this distance is at least a clinical margin provides formal evidence that the regional differences in treatment benefit are acceptably small on this scale.

Our method has two advantages over using nonrejection of equality as evidence of regional exchangeability.
First, when the regional CATE curves are identical, the power of the proposed equivalence test approaches one as the regional sample sizes increase.
Second, even when the curves differ, the probability of establishing equivalence approaches one for any fixed distance below the equivalence margin.
Thus, our method is well suited to establishing regional CATE exchangeability within a clinical margin.
Moreover, our method also allows investigators to assess the sensitivity of regional exchangeability.
As illustrated by PPH Study A, investigators can apply our method across a range of equivalence margins and identify the smallest margin yielding \(p\leq 0.05\).
This margin represents the strictest tolerance for the difference in treatment benefit at which the data support equivalence.

\bibliographystyle{chicago}
\bibliography{references}

\begin{table}[htbp]
\centering
\caption{Exchangeability declaration rates (\%) for two regions with sample sizes $(n_r,n_m)=(100,200)$.}
\label{tab:n1-100}
\setlength{\tabcolsep}{2pt}\small
\begin{tabular*}{\linewidth}{@{\extracolsep{\fill}}llr rrrrr rrrrr@{}}
\toprule
\multirow{2}{*}{Baseline} & \multirow{2}{*}{Method} & \multirow{2}{*}{$d=0$} & \multicolumn{5}{c}{$\delta(x)=d$} & \multicolumn{5}{c}{$\delta(x)=d x_2/\sqrt{1.8}$} \\
\cmidrule(lr){4-8}\cmidrule(l){9-13}
 & & & 0.25 & 0.50 & 0.75 & 1.00 & 1.25 & 0.25 & 0.50 & 0.75 & 1.00 & 1.25 \\
\midrule
(i) Linear & Algorithm~\ref{alg:pair-dml} & 84.5 & 74.8 & 47.8 & 21.6 & 4.3 & 0.8 & 74.8 & 49.9 & 21.7 & 5.2 & 0.7 \\
 & CATEHet & 88.2 & 85.9 & 84.4 & 82.1 & 80.1 & 77.7 & 88.5 & 89.3 & 89.5 & 89.8 & 89.7 \\
 & ANCOVA & 92.5 & 82.1 & 36.2 & 4.2 & 0.1 & 0.1 & 81.5 & 41.8 & 6.7 & 0.2 & 0.0 \\
 & PCM & 91.2 & 84.8 & 66.9 & 40.3 & 21.7 & 10.9 & 85.6 & 70.4 & 47.3 & 27.6 & 16.7 \\
\addlinespace[2pt]
(ii) Quadratic & Algorithm~\ref{alg:pair-dml} & 84.5 & 74.8 & 47.8 & 21.6 & 4.3 & 0.8 & 74.8 & 49.9 & 21.7 & 5.2 & 0.7 \\
 & CATEHet & 92.2 & 91.1 & 90.5 & 87.9 & 85.9 & 83.3 & 92.2 & 92.3 & 92.7 & 93.2 & 93.2 \\
 & ANCOVA & 74.8 & 73.6 & 70.9 & 64.4 & 54.1 & 44.0 & 73.5 & 69.8 & 65.1 & 56.4 & 47.2 \\
 & PCM & 89.8 & 87.8 & 78.6 & 61.1 & 42.9 & 27.2 & 88.5 & 80.2 & 65.6 & 49.8 & 33.8 \\
\addlinespace[2pt]
(iii) Cubic & Algorithm~\ref{alg:pair-dml} & 84.5 & 74.8 & 47.8 & 21.5 & 4.4 & 0.8 & 74.8 & 50.0 & 21.7 & 5.2 & 0.7 \\
 & CATEHet & 94.1 & 93.4 & 93.4 & 92.2 & 91.6 & 90.8 & 94.0 & 94.1 & 94.1 & 94.3 & 94.4 \\
 & ANCOVA & 77.7 & 77.4 & 76.5 & 73.5 & 70.3 & 66.0 & 77.7 & 75.9 & 74.1 & 70.4 & 66.8 \\
 & PCM & 83.7 & 81.9 & 79.6 & 74.9 & 66.2 & 55.5 & 81.9 & 79.9 & 73.7 & 66.9 & 58.9 \\
\addlinespace[2pt]
(iv) Sine & Algorithm~\ref{alg:pair-dml} & 84.1 & 74.5 & 48.1 & 21.6 & 4.9 & 0.6 & 75.0 & 49.8 & 22.6 & 5.8 & 0.7 \\
 & CATEHet & 88.6 & 86.9 & 84.7 & 82.9 & 79.7 & 77.1 & 88.8 & 89.4 & 89.2 & 89.6 & 89.8 \\
 & ANCOVA & 89.0 & 81.8 & 49.0 & 11.9 & 1.0 & 0.2 & 79.7 & 53.1 & 18.5 & 2.5 & 0.1 \\
 & PCM & 89.9 & 86.9 & 73.5 & 53.7 & 33.1 & 17.5 & 87.4 & 78.5 & 60.9 & 40.2 & 24.0 \\
\addlinespace[2pt]
(v) Shifted & Algorithm~\ref{alg:pair-dml} & 84.5 & 74.8 & 47.8 & 21.6 & 4.3 & 0.8 & 74.8 & 49.9 & 21.7 & 5.2 & 0.7 \\
 & CATEHet & 88.1 & 86.7 & 84.8 & 83.3 & 81.9 & 78.9 & 88.7 & 89.1 & 89.4 & 89.4 & 89.5 \\
 & ANCOVA & 0.0 & 0.0 & 0.0 & 0.0 & 0.0 & 0.0 & 0.0 & 0.0 & 0.0 & 0.0 & 0.0 \\
 & PCM & 0.2 & 0.2 & 0.2 & 0.2 & 0.2 & 0.2 & 0.2 & 0.2 & 0.2 & 0.2 & 0.1 \\
\bottomrule
\end{tabular*}
\end{table}

\begin{table}[htbp]
\centering
\caption{Exchangeability declaration rates (\%) for two regions with sample sizes $(n_r,n_m)=(200,400)$.}
\label{tab:n1-200}
\setlength{\tabcolsep}{2pt}\small
\begin{tabular*}{\linewidth}{@{\extracolsep{\fill}}llr rrrrr rrrrr@{}}
\toprule
\multirow{2}{*}{Baseline} & \multirow{2}{*}{Method} & \multirow{2}{*}{$d=0$} & \multicolumn{5}{c}{$\delta(x)=d$} & \multicolumn{5}{c}{$\delta(x)=d x_2/\sqrt{1.8}$} \\
\cmidrule(lr){4-8}\cmidrule(l){9-13}
 & & & 0.25 & 0.50 & 0.75 & 1.00 & 1.25 & 0.25 & 0.50 & 0.75 & 1.00 & 1.25 \\
\midrule
(i) Linear & Algorithm~\ref{alg:pair-dml} & 99.7 & 98.7 & 86.5 & 37.8 & 5.6 & 0.1 & 98.9 & 85.5 & 36.6 & 6.0 & 0.0 \\
 & CATEHet & 66.2 & 59.3 & 53.1 & 46.7 & 39.8 & 32.9 & 67.2 & 68.9 & 70.2 & 70.9 & 71.9 \\
 & ANCOVA & 91.1 & 63.4 & 6.9 & 0.1 & 0.0 & 0.0 & 65.8 & 7.3 & 0.3 & 0.0 & 0.0 \\
 & PCM & 90.3 & 78.7 & 36.5 & 9.0 & 1.4 & 0.9 & 77.5 & 36.9 & 8.1 & 2.6 & 1.5 \\
\addlinespace[2pt]
(ii) Quadratic & Algorithm~\ref{alg:pair-dml} & 99.7 & 98.7 & 86.5 & 37.8 & 5.6 & 0.1 & 98.9 & 85.5 & 36.6 & 6.0 & 0.0 \\
 & CATEHet & 75.3 & 70.8 & 66.5 & 60.7 & 56.1 & 50.7 & 75.9 & 76.6 & 77.5 & 78.1 & 78.6 \\
 & ANCOVA & 74.8 & 72.2 & 64.7 & 53.8 & 36.8 & 20.4 & 72.8 & 65.6 & 54.7 & 40.9 & 26.7 \\
 & PCM & 90.2 & 82.8 & 55.5 & 21.1 & 6.7 & 3.6 & 83.0 & 55.8 & 23.1 & 7.1 & 3.5 \\
\addlinespace[2pt]
(iii) Cubic & Algorithm~\ref{alg:pair-dml} & 99.7 & 98.7 & 86.5 & 37.8 & 5.6 & 0.1 & 98.9 & 85.5 & 36.6 & 6.0 & 0.0 \\
 & CATEHet & 85.5 & 83.0 & 79.7 & 76.6 & 71.7 & 68.3 & 86.0 & 86.9 & 87.3 & 87.3 & 87.5 \\
 & ANCOVA & 79.2 & 77.5 & 74.6 & 69.1 & 63.1 & 55.2 & 78.1 & 75.1 & 71.2 & 64.9 & 55.8 \\
 & PCM & 85.8 & 83.7 & 76.0 & 59.7 & 38.8 & 20.9 & 83.5 & 75.7 & 58.6 & 41.2 & 23.5 \\
\addlinespace[2pt]
(iv) Sine & Algorithm~\ref{alg:pair-dml} & 99.6 & 98.8 & 85.8 & 37.7 & 5.3 & 0.1 & 99.2 & 85.3 & 37.3 & 6.0 & 0.1 \\
 & CATEHet & 66.5 & 60.2 & 53.7 & 47.6 & 40.9 & 34.0 & 67.7 & 68.4 & 69.1 & 69.9 & 71.3 \\
 & ANCOVA & 87.4 & 69.6 & 17.2 & 0.3 & 0.0 & 0.0 & 69.1 & 18.0 & 1.2 & 0.0 & 0.0 \\
 & PCM & 88.4 & 83.0 & 54.4 & 18.9 & 4.4 & 1.9 & 82.1 & 51.0 & 18.2 & 5.9 & 2.4 \\
\addlinespace[2pt]
(v) Shifted & Algorithm~\ref{alg:pair-dml} & 99.7 & 98.7 & 86.5 & 37.8 & 5.6 & 0.1 & 98.9 & 85.5 & 36.6 & 6.0 & 0.0 \\
 & CATEHet & 70.3 & 65.5 & 60.0 & 54.4 & 48.0 & 42.1 & 71.3 & 72.2 & 73.2 & 73.5 & 74.6 \\
 & ANCOVA & 0.0 & 0.0 & 0.0 & 0.0 & 0.0 & 0.0 & 0.0 & 0.0 & 0.0 & 0.0 & 0.0 \\
 & PCM & 0.0 & 0.0 & 0.0 & 0.0 & 0.0 & 0.0 & 0.0 & 0.0 & 0.0 & 0.0 & 0.0 \\
\bottomrule
\end{tabular*}
\end{table}

\begin{table}[htbp]
\centering\small
\caption{PPH Study A participants before trimming ($n=978$).
Continuous baseline measures are means (standard deviations).}
\label{tab:ppha-cohort}
\setlength{\tabcolsep}{3pt}
\begin{tabular*}{\linewidth}{@{\extracolsep{\fill}}llll@{}}
\toprule
 & Egypt & Vietnam & Ecuador \\
\midrule
Misoprostol / Oxytocin & 198 / 197 & 127 / 131 & 163 / 162 \\
Age (years) & 26.2 (5.1) & 25.7 (4.8) & 23.7 (6.2) \\
Adjusted haemoglobin (g/dL) & 10.96 (1.19) & 11.92 (1.30) & 11.90 (1.33) \\
Blood loss at treatment initiation (mL) & 648.6 (59.8) & 758.8 (128.1) & 880.9 (197.2) \\
\midrule
\multicolumn{4}{@{}l}{Additional blood loss from treatment initiation to cessation of bleeding (mL)} \\
\quad Mean with misoprostol & 190.6 & 263.0 & 292.8 \\
\quad Mean with oxytocin & 188.1 & 176.0 & 204.3 \\
\quad Mean difference (95\% CI) & 2.5 ($-16.7$, 21.6) & 87.0 (41.0, 133.1) & 88.4 (37.2, 139.6) \\
\bottomrule
\end{tabular*}
\end{table}

\begin{table}[htbp]
\centering\small
\caption{Equality tests comparing each country with Egypt after trimming.
Each method declares exchangeability (\ding{51}) if none of its tests rejects at the 5\% level and non-exchangeability (\ding{55}) otherwise.}
\label{tab:ppha-tests}
\setlength{\tabcolsep}{3pt}
\begin{tabular*}{\linewidth}{@{\extracolsep{\fill}}llcccc@{}}
\toprule
\multirow{2}{*}{Method} & \multirow{2}{*}{Comparison} & \multicolumn{2}{c}{Vietnam--Egypt} & \multicolumn{2}{c}{Ecuador--Egypt} \\
\cmidrule(lr){3-4}\cmidrule(l){5-6}
 & & $p$-value & Exchangeable & $p$-value & Exchangeable \\
\midrule
CATEHet & CATE & 0.633 & \ding{51} & 0.459 & \ding{51} \\
\addlinespace
\multirow{2}{*}{ANCOVA} & Oxytocin & $<0.001$ & \multirow{2}{*}{\ding{55}} & 0.032 & \multirow{2}{*}{\ding{55}} \\
 & Misoprostol & $<0.001$ & & $<0.001$ & \\
\addlinespace
\multirow{2}{*}{PCM} & Oxytocin & 0.333 & \multirow{2}{*}{\ding{51}} & 0.490 & \multirow{2}{*}{\ding{51}} \\
 & Misoprostol & 0.463 & & 0.159 & \\
\bottomrule
\end{tabular*}
\end{table}

\clearpage
\pdfbookmark[0]{Supporting Information}{si}
\setcounter{section}{0}
\setcounter{figure}{0}
\setcounter{table}{0}
\setcounter{equation}{0}
\setcounter{lemma}{0}
\renewcommand{\thesection}{S\arabic{section}}
\renewcommand{\thefigure}{S\arabic{figure}}
\renewcommand{\thetable}{S\arabic{table}}
\renewcommand{\theequation}{S.\arabic{equation}}
\renewcommand{\theHsection}{supp.\arabic{section}}
\renewcommand{\theHfigure}{supp.\arabic{figure}}
\renewcommand{\theHtable}{supp.\arabic{table}}
\renewcommand{\theHequation}{supp.\arabic{equation}}
\def\E{\mathrm{E}}
\renewcommand{\proofname}{\textbf{\upshape Proof}}

\begin{center}
  {\LARGE Supporting Information for\\
  \textit{\SIpaperTitle}\par}
  \vspace{1.5em}
  \large
  \SIauthors
  \correspondingauthornote
\end{center}

\section{Proofs}
\subsection{Conditions}\label{sec:eq-conditions}
We need the following regularity conditions.
\begin{enumerate}[label=(C\arabic*),leftmargin=*]
\item\label{eqcond:sampling} $n_k-\lambda_k(n_r+n_m)=o(\sqrt{n_r+n_m})$.
The two regional samples are independent.
Within region $k$, participants are i.i.d.\ and $T\mid X,R=k$ is Bernoulli with known probability $p_k(X)$ bounded away from zero and one.
\item\label{eqcond:moments} Let $Q_k=\E_k\{b(X)b(X)^\top\}$, $u_k=\Gamma_k(c_k)-b(X)^\top\beta_k$, and $\psi_k=Q_k^{-1}b(X)u_k$.
The basis vector $b(x)$ is bounded on the covariate support $\mathcal X$, with $C_b=\sup_{x\in\mathcal X}\|b(x)\|<\infty$.
The matrices $Q_k$, $M$ and $\Omega_k=\E_k(\psi_k\psi_k^\top)$ are finite and positive definite, and $\E_k(Y^2)<\infty$.
\item\label{eqcond:learning}
The numbers of folds $J$ and repetitions $L$ are fixed.
The regional samples are randomly partitioned into $J$ folds of (approximately) equal size, and $\widehat c_k^{(-j)}$ is $L_2(P_{X\mid R=k})$-consistent for each combination of $c_k$ and $j$.
\end{enumerate}
Write $b_{k,i}=b(X_{k,i})$.

\subsection{Proof of Theorem~\ref{thm:eq-convergence}}\label{sec:eq-joint-proof}
\renewcommand{\thelemma}{S\arabic{lemma}}
\begin{lemma}\label{thm:eq-joint}
Let $q$ be the dimension of $b(x)$.
Under the assumptions of Theorem~\ref{thm:eq-convergence},
\[
 \sqrt{n_r+n_m}\bigl(\widehat v-v,\,\widehat M-M\bigr)\xrightarrow{d}(G_v,G),
\]
where $G_v$ is a $q$-dimensional random vector following a multivariate normal distribution with mean zero and covariance matrix
\[
 \Sigma=\frac{\Omega_r}{\lambda_r}+\frac{\Omega_m}{\lambda_m},
\]
$G$ is a symmetric $q\times q$ random matrix, and the entries on and above its diagonal are jointly normal with mean zero.
For every fixed symmetric $q\times q$ matrix $A$,
\[
 \operatorname{tr}(AG)\sim N\!\left(0,\sum_{k\in\{r,m\}}\lambda_k\var_k\{b(X)^\top A b(X)\}\right).
\]
The random vector $G_v$ and the random matrix $G$ are independent.
\end{lemma}

\begin{proof}
Fix one cross-fitting repetition.
Following the proof strategy of \citet{semenova2021}, we condition on the fold assignments and the training data outside $\mathcal I_{k,j}$.
Let $\mathcal F$ denote the $\sigma$-field generated by this information.
Given $\mathcal F$, the function $r_{k,j}=\widehat c_k^{(-j)}-c_k$ is fixed, and the observations in $\mathcal I_{k,j}$ remain independent draws from region $k$.
For $i\in \mathcal I_{k,j}$, subtracting the signal in \eqref{eq:pair-c-signal} from the estimated signal in \eqref{eq:pseudo-outcome} gives
\[
 \epsilon_{k,i}
 =\widehat\phi_{k,i}-\Gamma_k(c_k)(X_{k,i})
 =-\frac{T_{k,i}-p_{k,i}}{p_{k,i}(1-p_{k,i})}\,r_{k,j}(X_{k,i}).
\]
By condition~\ref{eqcond:sampling}, given $X_{k,i}$ and $\mathcal F$, the treatment indicator $T_{k,i}$ has a Bernoulli distribution with probability $p_{k,i}$.
Its conditional mean and variance give
\[
 \E(\epsilon_{k,i}\mid X_{k,i},\mathcal F)=0,\qquad
 \E(\epsilon_{k,i}^2\mid X_{k,i},\mathcal F)
 =\frac{r_{k,j}(X_{k,i})^2}{p_{k,i}(1-p_{k,i})}
 \le C r_{k,j}(X_{k,i})^2,
\]
where $C$ is finite because the assignment probabilities are bounded away from zero and one.

Let $Z_i=b_{k,i}\epsilon_{k,i}$.
By iterated expectation,
\[
 \E(Z_i\mid\mathcal F)
 =\E\!\left[b_{k,i}\E(\epsilon_{k,i}\mid X_{k,i},\mathcal F)\mid\mathcal F\right]=0.
\]
Expanding the squared norm gives
\[
 \left\|\sum_{i\in \mathcal I_{k,j}}Z_i\right\|^2
 =\sum_{i\in \mathcal I_{k,j}}\|Z_i\|^2+2\sum_{\substack{i,h\in \mathcal I_{k,j}\\i<h}}Z_i^\top Z_h.
\]
For $i\ne h$ in $\mathcal I_{k,j}$, the two vectors share the same fitted function, but given $\mathcal F$ each depends only on its own observation.
Conditional independence therefore gives
\[
 \E(Z_i^\top Z_h\mid\mathcal F)
 =\E(Z_i\mid\mathcal F)^\top\E(Z_h\mid\mathcal F)=0.
\]
Only the diagonal terms contribute to the conditional second moment, so
\[
 \begin{aligned}
 \E\!\left[\left\|\frac{1}{\sqrt{n_k}}\sum_{i\in \mathcal I_{k,j}}Z_i\right\|^2
      \,\middle|\,\mathcal F\right]
 &=\frac{1}{n_k}\sum_{i\in \mathcal I_{k,j}}\E\!\left[\|b_{k,i}\|^2\epsilon_{k,i}^2\mid\mathcal F\right]\\
 &\le \frac{C|\mathcal I_{k,j}|}{n_k}\E_k\!\left[\|b(X)\|^2r_{k,j}(X)^2\right].
 \end{aligned}
\]
Here $\E_k$ averages over a fresh draw of $X$ from region $k$ with $r_{k,j}$ held fixed.

For the bootstrap covariance calculation, we also need a bound on the weighted mean squared error.
Applying the same bound on $\E(\epsilon_{k,i}^2\mid X_{k,i},\mathcal F)$ to each summand gives
\[
 \E\!\left[\frac{1}{n_k}\sum_{i\in \mathcal I_{k,j}}(1+\|b_{k,i}\|^2)\epsilon_{k,i}^2
     \,\middle|\,\mathcal F\right]
 \le \frac{C|\mathcal I_{k,j}|}{n_k}\E_k\!\left[(1+\|b(X)\|^2)r_{k,j}(X)^2\right].
\]
Since $|\mathcal I_{k,j}|/n_k\le 1$, condition~\ref{eqcond:moments} bounds both expressions by
\[
 C(1+C_b^2)\E_k[r_{k,j}(X)^2]=o_p(1),
\]
where the last equality follows from condition~\ref{eqcond:learning}.
Applying Markov's inequality conditionally on $\mathcal F$ for each fold and summing over the fixed number of folds gives, for each
$k\in\{r,m\}$,
\[
 \frac1{\sqrt{n_k}}\sum_{i=1}^{n_k}
 b_{k,i}\epsilon_{k,i}=o_p(1),
 \qquad
 \frac1{n_k}\sum_{i=1}^{n_k}
 (1+\|b_{k,i}\|^2)\epsilon_{k,i}^2=o_p(1).
\]
Let $\epsilon_{k,i}^{(\ell)}$ denote the signal error in repetition $\ell$ and write
$\bar\epsilon_{k,i}=L^{-1}\sum_{\ell=1}^L\epsilon_{k,i}^{(\ell)}$.
The first bound holds for $\bar\epsilon_{k,i}$ by linearity and the second by Jensen's inequality, since $L$ is fixed.

The signal in \eqref{eq:pseudo-outcome} is affine in the fitted value of $c_k$.
Thus averaging the $L$ predictions in Algorithm~\ref{alg:pair-dml} gives the pseudo-outcome
\[
 \widehat\phi_{k,i}
 =\Gamma_k(c_k)(X_{k,i})+\bar\epsilon_{k,i}
 =b_{k,i}^\top\beta_k+u_{k,i}+\bar\epsilon_{k,i},
\]
where the last equality follows from the definition of $u_k$ in condition~\ref{eqcond:moments}.
Substituting this expression into the OLS normal equations in region $k$ gives
\[
 \begin{aligned}
 0
 &=\sum_{i=1}^{n_k}b_{k,i}
    \bigl(\widehat\phi_{k,i}-b_{k,i}^\top\widehat\beta_k\bigr)\\
 &=\sum_{i=1}^{n_k}b_{k,i}b_{k,i}^\top(\beta_k-\widehat\beta_k)
   +\sum_{i=1}^{n_k}b_{k,i}u_{k,i}
   +\sum_{i=1}^{n_k}b_{k,i}\bar\epsilon_{k,i}.
 \end{aligned}
\]
Using $S_k=\sum_{i=1}^{n_k}b_{k,i}b_{k,i}^\top$ and dividing by $\sqrt{n_k}$, we obtain
\[
 \frac{S_k}{n_k}\sqrt{n_k}(\widehat\beta_k-\beta_k)
 =\frac{1}{\sqrt{n_k}}\sum_{i=1}^{n_k}b_{k,i}u_{k,i}
  +\frac{1}{\sqrt{n_k}}\sum_{i=1}^{n_k}b_{k,i}\bar\epsilon_{k,i}.
\]
The second term on the right is $o_p(1)$ by the first bound above.
For the first term, \eqref{eq:pair-c-signal} and $\Delta_k(X)=b(X)^\top\beta_k$ give
\[
 u_k=\frac{T-p_k(X)}{p_k(X)\{1-p_k(X)\}}\{Y-m_{k,T}(X)\}.
\]
Hence $\E_k(u_k\mid X,T)=0$, so $b(X)u_k$ has mean zero.
Its covariance is $Q_k\Omega_k Q_k$ by the definition of $\psi_k$.
The multivariate central limit theorem therefore gives
$n_k^{-1/2}\sum_{i=1}^{n_k}b_{k,i}u_{k,i}=O_p(1)$.

By the law of large numbers, $S_k/n_k\xrightarrow{p}Q_k$.
Since $Q_k$ is positive definite, $(S_k/n_k)^{-1}=Q_k^{-1}+o_p(1)$.
Multiplying by this inverse and using $o_p(1)O_p(1)=o_p(1)$ yields
\[
 \begin{aligned}
 \sqrt{n_k}(\widehat\beta_k-\beta_k)
 &=\left(\frac{S_k}{n_k}\right)^{-1}
   \frac{1}{\sqrt{n_k}}\sum_{i=1}^{n_k}b_{k,i}u_{k,i}+o_p(1)\\
 &=\frac{1}{\sqrt{n_k}}\sum_{i=1}^{n_k}Q_k^{-1}b_{k,i}u_{k,i}+o_p(1)\\
 &=\frac{1}{\sqrt{n_k}}\sum_{i=1}^{n_k}\psi_{k,i}+o_p(1)
 \xrightarrow{d}N(0,\Omega_k).
 \end{aligned}
\]

Write $n=n_r+n_m$. Since $\widehat v=\widehat\beta_m-\widehat\beta_r$,
\[
 \sqrt n(\widehat v-v)
 =\sqrt{\frac{n}{n_m}}\,\sqrt{n_m}(\widehat\beta_m-\beta_m)
 -\sqrt{\frac{n}{n_r}}\,\sqrt{n_r}(\widehat\beta_r-\beta_r).
\]
The two regional samples are independent, so the covariance matrices of the two limiting terms add.
Since $n_k/n\to\lambda_k$, Slutsky's theorem gives
\[
 \sqrt n(\widehat v-v)\xrightarrow{d}G_v,\qquad
 \operatorname{cov}(G_v)=\frac{\Omega_m}{\lambda_m}+\frac{\Omega_r}{\lambda_r}=\Sigma.
\]

We next derive the expansion of $\widehat M$.
In \eqref{eq:pair-emp-distance}, region $k$ has weight $n_k/n$ in $\widehat M$ and weight $\lambda_k$ in $M$.
Adding and subtracting $\sum_{k\in\{r,m\}}(n_k/n)Q_k$ gives
\[
 \begin{aligned}
 \widehat M-M
 &=\frac{1}{n}\sum_{k\in\{r,m\}}\sum_{i=1}^{n_k}b_{k,i}b_{k,i}^\top
   -\sum_{k\in\{r,m\}}\lambda_k Q_k\\
 &=\sum_{k\in\{r,m\}}\left(\frac{1}{n}\sum_{i=1}^{n_k}b_{k,i}b_{k,i}^\top
   -\frac{n_k}{n}Q_k\right)
   +\sum_{k\in\{r,m\}}\left(\frac{n_k}{n}-\lambda_k\right)Q_k\\
 &=\frac{1}{n}\sum_{k\in\{r,m\}}\sum_{i=1}^{n_k}
   \bigl(b_{k,i}b_{k,i}^\top-Q_k\bigr)
   +\sum_{k\in\{r,m\}}\left(\frac{n_k}{n}-\lambda_k\right)Q_k.
 \end{aligned}
\]
By condition~\ref{eqcond:sampling}, $n_k-\lambda_k n=o(\sqrt n)$ for each region.
Since each $Q_k$ is a fixed finite matrix, the second term satisfies
\[
 \sqrt n\sum_{k\in\{r,m\}}\left(\frac{n_k}{n}-\lambda_k\right)Q_k
 =\sum_{k\in\{r,m\}}\frac{n_k-\lambda_k n}{\sqrt n}\,Q_k=o(1).
\]
Thus
\[
 \sqrt n(\widehat M-M)
 =\frac{1}{\sqrt n}\sum_{k\in\{r,m\}}\sum_{i=1}^{n_k}
   \bigl(b_{k,i}b_{k,i}^\top-Q_k\bigr)+o(1).
\]

To establish the joint distribution, write $H_k(X)=b(X)b(X)^\top-Q_k$ and let $H_{k,ab}(X)$ denote its $(a,b)$ entry.
Since $\E_k(u_k\mid X,T)=0$, iterated expectation gives
\[
 \E_k(\psi_k\mid X)=Q_k^{-1}b(X)\E_k(u_k\mid X)=0.
\]
Each $H_{k,ab}(X)$ is a function of $X$ alone. Hence
\[
 \begin{aligned}
 \operatorname{cov}_k\{\psi_k,H_{k,ab}(X)\}
 &=\E_k\{\psi_k H_{k,ab}(X)\}\\
 &=\E_k\!\left\{H_{k,ab}(X)\E_k(\psi_k\mid X)\right\}=0.
 \end{aligned}
\]
Under condition~\ref{eqcond:moments}, $\psi_k$ and all entries of $H_k(X)$ have finite second moments.
Applying the multivariate central limit theorem jointly to $\psi_k$ and the entries on and above the diagonal of $H_k(X)$ gives
\[
 \frac{1}{\sqrt{n_k}}\sum_{i=1}^{n_k}
 \bigl(\psi_{k,i},H_k(X_{k,i})\bigr)
 \xrightarrow{d}(U_k,V_k),
\]
where the random vector $U_k$ and the symmetric random matrix $V_k$ are jointly Gaussian with mean zero.
The covariance calculation above shows that $U_k$ is uncorrelated with every entry of $V_k$.
Joint normality therefore implies that $U_k$ and $V_k$ are independent.

By condition~\ref{eqcond:sampling}, the pairs $(U_r,V_r)$ and $(U_m,V_m)$ are independent.
Combining the two expansions above and using $n_k/n\to\lambda_k$ gives
\[
 G_v=\frac{U_m}{\sqrt{\lambda_m}}-\frac{U_r}{\sqrt{\lambda_r}},
 \qquad
 G=\sqrt{\lambda_m}\,V_m+\sqrt{\lambda_r}\,V_r.
\]
Thus $(U_r,U_m)$ is independent of $(V_r,V_m)$, so $G_v$ and $G$ are independent.
Finally, for any fixed symmetric matrix $A$, the identity
$\operatorname{tr}\{AH_k(X)\}=b(X)^\top A b(X)-\operatorname{tr}(AQ_k)$ gives
\[
 \var\{\operatorname{tr}(AG)\}
 =\sum_{k\in\{r,m\}}\lambda_k\var\{\operatorname{tr}(AV_k)\}
 =\sum_{k\in\{r,m\}}\lambda_k\var_k\{b(X)^\top A b(X)\}.
\]
\end{proof}

\begin{proof}[Proof of Theorem~\ref{thm:eq-convergence}]
For a vector $z\in\mathbb R^q$ and a symmetric positive semidefinite $q\times q$ matrix $A$, define $D(z,A)=(z^\top A z)^{1/2}$.
By Lemma~\ref{thm:eq-joint} and continuity of $D(z,A)$, $\widehat d\xrightarrow{p} d$.
For $d>0$, we expand $D$ about $(v,M)$.
For a vector $h$ and a symmetric matrix $H$, differentiating with respect to $t$ gives
\[
 \dot D(h,H)
 =\left.\frac{\mathrm d}{\mathrm dt}D(v+th,M+tH)\right|_{t=0}
 =\frac{2v^\top Mh+v^\top Hv}{2d}.
\]
Applying the delta method to the joint limit in Lemma~\ref{thm:eq-joint} gives
\[
 \sqrt{n_r+n_m}(\widehat d-d)\xrightarrow{d} \dot D(G_v,G)
 =\frac{v^\top M G_v}{d}+\frac{v^\top Gv}{2d}.
\]
The limit is normal with variance
\begin{equation}\label{eq:pair-distance-var}
 \sigma_d^2=\frac{v^\top M\Sigma Mv}{d^2}
   +\frac{1}{4d^2}\sum_k\lambda_k\var_k\!\left[\{b(X)^\top v\}^2\right].
\end{equation}
Positive definiteness of $M$ and $\Sigma$ makes the first term positive.
If $d=0$, then $v=0$ and the continuous mapping theorem gives $\sqrt{n_r+n_m}\,\widehat d\xrightarrow{d}(G_v^\top M G_v)^{1/2}$.
\end{proof}

\subsection{Proof of Theorem~\ref{thm:eq-bootstrap}}\label{sec:eq-boot-proof}
Write $n=n_r+n_m$. We show that the bootstrap reproduces the joint distribution in Lemma~\ref{thm:eq-joint} after centering the coefficient difference at $\tilde v$ and the moment matrix at $\widehat M$.
Let $\Pr^*$ and $\E^*$ denote probability and expectation conditional on the observed data and all cross-fitting splits.
Under this conditioning, the fitted pseudo-outcomes are fixed and only the bootstrap multipliers are random.
We use $\xrightarrow{d^*}$ for conditional weak convergence in probability and write $R_n^*=o_{p^*}(1)$ if $\Pr^*(\|R_n^*\|>\varepsilon)\xrightarrow{p}0$ for every $\varepsilon>0$.

\begin{lemma}\label{thm:eq-boot-joint}
Under the assumptions of Theorem~\ref{thm:eq-bootstrap}, the bootstrap in \eqref{eq:population-bootstrap} satisfy
\[
 \sqrt n\bigl(v^*-\tilde v,\,M^*-\widehat M\bigr)
 \xrightarrow{d^*}(G_v,G).
\]
\end{lemma}

\begin{proof}
Fix a region $k\in\{r,m\}$. Define
\[
 \widehat Q_k=\frac{S_k}{n_k},\qquad
 \widehat u_{k,i}=\widehat\phi_{k,i}-b_{k,i}^\top\widehat\beta_k,\qquad
 \widehat\psi_{k,i}=\widehat Q_k^{-1}b_{k,i}\widehat u_{k,i}.
\]
The coefficient contribution saved in Algorithm~\ref{alg:pair-dml} is $\widehat\psi_{k,i}/n_k$.
By the pseudo-outcome decomposition in the proof of Lemma~\ref{thm:eq-joint},
\[
 \widehat u_{k,i}-u_{k,i}
 =\bar\epsilon_{k,i}-b_{k,i}^\top(\widehat\beta_k-\beta_k).
\]
Using $(a-b)^2\le 2a^2+2b^2$ and the Cauchy--Schwarz inequality, we obtain
\[
 \begin{aligned}
 &\frac1{n_k}\sum_{i=1}^{n_k}\|b_{k,i}\|^2(\widehat u_{k,i}-u_{k,i})^2\\
 &\quad\le \frac{2}{n_k}\sum_{i=1}^{n_k}\|b_{k,i}\|^2\bar\epsilon_{k,i}^2
 +2\|\widehat\beta_k-\beta_k\|^2
       \frac1{n_k}\sum_{i=1}^{n_k}\|b_{k,i}\|^4=o_p(1).
 \end{aligned}
\]
The first term is $o_p(1)$ by the weighted mean-square bound in the proof of Lemma~\ref{thm:eq-joint}.
By condition~\ref{eqcond:moments}, $n_k^{-1}\sum_{i=1}^{n_k}\|b_{k,i}\|^4\le C_b^4$, so the second term is $o_p(1)$ by consistency of $\widehat\beta_k$.
Now write
\[
 \widehat\psi_{k,i}-\psi_{k,i}
 =\widehat Q_k^{-1}b_{k,i}(\widehat u_{k,i}-u_{k,i})
  +(\widehat Q_k^{-1}-Q_k^{-1})b_{k,i}u_{k,i}.
\]
Since $\widehat Q_k^{-1}\xrightarrow{p}Q_k^{-1}$ and $b_{k,i}u_{k,i}=Q_k\psi_{k,i}$ has a finite second moment, the preceding bound and the law of large numbers give
\begin{equation}\label{eq:boot-psi-ms}
 \frac1{n_k}\sum_{i=1}^{n_k}\|\widehat\psi_{k,i}-\psi_{k,i}\|^2=o_p(1).
\end{equation}

We next express the two regional bootstrap updates in terms of the independent exponential multipliers.
Define the random vector $U_k^*$ and the symmetric random matrix $V_k^*$ by
\[
 U_k^*=\frac1{\sqrt{n_k}}\sum_{i=1}^{n_k}(\omega_{k,i}^*-1)\widehat\psi_{k,i},
 \qquad
 V_k^*=\frac1{\sqrt{n_k}}\sum_{i=1}^{n_k}(\omega_{k,i}^*-1)b_{k,i}b_{k,i}^\top.
\]
Let $\bar e_k^*=n_k^{-1}\sum_{i=1}^{n_k}e_{k,i}^*$ and $\xi_{k,i}^*=e_{k,i}^*-1$.
For any vectors or matrices $F_{k,i}$ with regional mean $\bar F_k$, the weights $\omega_{k,i}^*=e_{k,i}^*/\bar e_k^*$ satisfy
\[
 \begin{aligned}
 \sum_{i=1}^{n_k}(\omega_{k,i}^*-1)F_{k,i}
 &=\frac1{\bar e_k^*}\sum_{i=1}^{n_k}(e_{k,i}^*-\bar e_k^*)F_{k,i}\\
 &=\frac1{\bar e_k^*}\sum_{i=1}^{n_k}\xi_{k,i}^*(F_{k,i}-\bar F_k).
 \end{aligned}
\]
The OLS normal equations give $\sum_{i=1}^{n_k}\widehat\psi_{k,i}=0$, whereas the regional mean of $b_{k,i}b_{k,i}^\top$ is $\widehat Q_k$.
Thus, writing $\widehat H_{k,i}=b_{k,i}b_{k,i}^\top-\widehat Q_k$, we have
\[
 (U_k^*,V_k^*)=\frac{1}{\bar e_k^*\sqrt{n_k}}
 \sum_{i=1}^{n_k}\xi_{k,i}^*(\widehat\psi_{k,i},\widehat H_{k,i}).
\]

To derive the joint law, fix $a\in\mathbb R^q$ and a symmetric $q\times q$ matrix $A$.
The same multiplier applies to both contributions from participant $i$, so
\[
 a^\top U_k^*+\operatorname{tr}(AV_k^*)
 =\frac{1}{\bar e_k^*\sqrt{n_k}}\sum_{i=1}^{n_k}\xi_{k,i}^*\widehat W_{k,i},
 \qquad
 \widehat W_{k,i}=a^\top\widehat\psi_{k,i}+\operatorname{tr}(A\widehat H_{k,i}).
\]
Let $W_{k,i}=a^\top\psi_{k,i}+\operatorname{tr}\{AH_k(X_{k,i})\}$, where $H_k(X)=b(X)b(X)^\top-Q_k$ as in Lemma~\ref{thm:eq-joint}.
Conditionally on the data and splits, the $\xi_{k,i}^*$ are independent with mean zero and variance one.
All cross terms therefore have conditional expectation zero, which gives
\[
 \E^*\!\left[\left\{\frac1{\sqrt{n_k}}\sum_{i=1}^{n_k}
 \xi_{k,i}^*(\widehat W_{k,i}-W_{k,i})\right\}^2\right]
 =\frac1{n_k}\sum_{i=1}^{n_k}(\widehat W_{k,i}-W_{k,i})^2=o_p(1).
\]
The last equality follows from \eqref{eq:boot-psi-ms} and $\widehat H_{k,i}-H_k(X_{k,i})=Q_k-\widehat Q_k\xrightarrow{p}0$.
By conditional Chebyshev's inequality, we therefore replace $\widehat W_{k,i}$ by $W_{k,i}$ inside the sum with an $o_{p^*}(1)$ error after scaling by $1/\sqrt{n_k}$.

The conditional variance of $n_k^{-1/2}\sum_{i=1}^{n_k}\xi_{k,i}^*W_{k,i}$ is
$n_k^{-1}\sum_{i=1}^{n_k}W_{k,i}^2\xrightarrow{p}\E_k(W_{k,1}^2)$.
For any $\eta>0$, the conditional Lindeberg sum is
\[
 L_{k,n}(\eta)=\frac1{n_k}\sum_{i=1}^{n_k}
 \E^*\!\left[(\xi_{k,i}^*W_{k,i})^2
 \1\{|\xi_{k,i}^*W_{k,i}|>\eta\sqrt{n_k}\}\right].
\]
Its expectation equals
$\E[(\xi_{k,1}^*W_{k,1})^2\1\{|\xi_{k,1}^*W_{k,1}|>\eta\sqrt{n_k}\}]$,
which tends to zero by dominated convergence because the multiplier is independent of $W_{k,1}$ and both have finite second moments.
Markov's inequality gives $L_{k,n}(\eta)\xrightarrow{p}0$.
Also, $\E^*[(\bar e_k^*-1)^2]=1/n_k$, so $\bar e_k^*-1=o_{p^*}(1)$.
The conditional Lindeberg central limit theorem and Slutsky's theorem now give
\[
 a^\top U_k^*+\operatorname{tr}(AV_k^*)
 \xrightarrow{d^*}N\!\left(0,\E_k(W_{k,1}^2)\right).
\]
If $\E_k(W_{k,1}^2)=0$, the sum converges to zero by the conditional variance bound.
In either case the limit has the law of $a^\top U_k+\operatorname{tr}(AV_k)$ in the proof of Lemma~\ref{thm:eq-joint}.
Since $a$ and $A$ are arbitrary, the Cram\'er--Wold device gives $(U_k^*,V_k^*)\xrightarrow{d^*}(U_k,V_k)$.

The two regions use independent multipliers. By \eqref{eq:population-bootstrap},
\[
 \begin{aligned}
 \sqrt n(v^*-\tilde v)
 &=\sqrt{\frac n{n_m}}\,U_m^*-\sqrt{\frac n{n_r}}\,U_r^*,\\
 \sqrt n(M^*-\widehat M)
 &=\sqrt{\frac{n_m}{n}}\,V_m^*+\sqrt{\frac{n_r}{n}}\,V_r^*.
 \end{aligned}
\]
Since $n_k/n\to\lambda_k$, these are the same limiting linear combinations that give $G_v$ and $G$ in Lemma~\ref{thm:eq-joint}.
\end{proof}

\begin{proof}[Proof of Theorem~\ref{thm:eq-bootstrap}]
We first derive the constrained fit in \eqref{eq:pop-center}.
Since $S_k/n_k\xrightarrow{p}Q_k$ for $k\in\{r,m\}$ and $\widehat M\xrightarrow{p}M$, all three sample matrices are positive definite with probability tending to one.
For a proposed coefficient difference $z$, write the two regional coefficients as
$\widehat\beta_k+\delta_k$, so $\delta_m-\delta_r=z-\widehat v$.
In region $k$, the increase in the residual sum of squares is
\[
 \begin{aligned}
 \sum_{i=1}^{n_k}\left\{(\widehat u_{k,i}-b_{k,i}^\top\delta_k)^2-\widehat u_{k,i}^2\right\}
 &=\delta_k^\top S_k\delta_k
   -2\delta_k^\top\sum_{i=1}^{n_k}b_{k,i}\widehat u_{k,i}\\
 &=\delta_k^\top S_k\delta_k,
 \end{aligned}
\]
where the OLS normal equations give the last equality.
Substitute $\delta_m=\delta_r+z-\widehat v$ into the sum of the two increases.
Differentiating with respect to $\delta_r$ gives the first-order condition
$S_r\delta_r+S_m\delta_m=0$.
Writing $w=S_m\delta_m=-S_r\delta_r$, we obtain
\[
 z-\widehat v=(S_m^{-1}+S_r^{-1})w,\qquad
 w=K_n(z-\widehat v),\qquad K_n=(S_r^{-1}+S_m^{-1})^{-1}.
\]
The minimum increase for this $z$ is therefore
\[
 w^\top(S_r^{-1}+S_m^{-1})w=(z-\widehat v)^\top K_n(z-\widehat v).
\]
When $\widehat d<d_0$, minimizing this expression over $z^\top\widehat Mz=d_0^2$ gives $\tilde v$.
When $\widehat d\ge d_0$, the unrestricted fit already satisfies the null and $\tilde v=\widehat v$.
Thus $\tilde d=D(\tilde v,\widehat M)=\max(\widehat d,d_0)$.

We next show that $\tilde v\xrightarrow{p}v$ under $H_0$.
If $d>d_0$, Theorem~\ref{thm:eq-convergence} gives $\Pr(\widehat d\ge d_0)\to1$, so the result follows from consistency of $\widehat v$.
If $d=d_0$, either case can occur.
On the event $0<\widehat d<d_0$, the vector $z_0=d_0\widehat v/\widehat d$ satisfies $z_0^\top\widehat M z_0=d_0^2$.
For a real symmetric $q\times q$ matrix $A$, let $\lambda_{\min}(A)$ and $\lambda_{\max}(A)$ denote its smallest and largest eigenvalues, respectively.
By the spectral theorem, for every $x\in\mathbb R^q$,
\[
 \lambda_{\min}(A)\|x\|^2\le x^\top A x\le \lambda_{\max}(A)\|x\|^2.
\]
Applying these bounds with $A=K_n$ and using the minimizing property of $\tilde v$ gives
\[
 \begin{aligned}
 \lambda_{\min}(K_n)\|\tilde v-\widehat v\|^2
 &\le (\tilde v-\widehat v)^\top K_n(\tilde v-\widehat v)\\
 &\le (z_0-\widehat v)^\top K_n(z_0-\widehat v)
 \le \lambda_{\max}(K_n)\|z_0-\widehat v\|^2.
 \end{aligned}
\]
Since $S_k/n\xrightarrow{p}\lambda_k Q_k$,
\[
 \frac{K_n}{n}\xrightarrow{p}
 \bigl\{(\lambda_r Q_r)^{-1}+(\lambda_m Q_m)^{-1}\bigr\}^{-1},
\]
which is positive definite by condition~\ref{eqcond:moments}.
Hence $\lambda_{\max}(K_n)/\lambda_{\min}(K_n)=O_p(1)$.
Also, $\widehat d\xrightarrow{p}d_0>0$, so $\Pr(\widehat d=0)\to0$ and
$\|z_0-\widehat v\|=|d_0/\widehat d-1|\,\|\widehat v\|=o_p(1)$ on the constrained case.
On the other case $\tilde v-\widehat v=0$.
It follows that $\tilde v-\widehat v=o_p(1)$ and $\tilde v\xrightarrow{p}v$ at the boundary as well.

To obtain the conditional distribution of $d^*$ under $H_0$, we expand $D(z,A)=(z^\top A z)^{1/2}$ about $(\tilde v,\widehat M)$.
For a vector $h$ and a symmetric matrix $H$, differentiating with respect to $t$ gives
\[
 \left.\frac{\mathrm d}{\mathrm dt}D(z+th,A+tH)\right|_{t=0}
 =\frac{2z^\top Ah+z^\top Hz}{2D(z,A)}
 \qquad\text{when }D(z,A)>0.
\]
Put $h^*=\sqrt n(v^*-\tilde v)$ and $H^*=\sqrt n(M^*-\widehat M)$.
By Lemma~\ref{thm:eq-boot-joint}, $(h^*,H^*)$ is conditionally bounded in probability.
Since $(\tilde v,\widehat M)\xrightarrow{p}(v,M)$ and $d\ge d_0>0$, the derivative is continuous in a neighborhood of the limit.
The first-order expansion therefore gives
\[
 \begin{aligned}
 \sqrt n(d^*-\tilde d)
 &=\frac{\tilde v^\top\widehat M h^*}{\tilde d}
   +\frac{\tilde v^\top H^*\tilde v}{2\tilde d}+o_{p^*}(1)\\
 &\xrightarrow{d^*}\frac{v^\top M G_v}{d}+\frac{v^\top Gv}{2d}.
 \end{aligned}
\]
This is the same normal limit as in Theorem~\ref{thm:eq-convergence}, with variance $\sigma_d^2$ given by \eqref{eq:pair-distance-var}.

We now relate the order statistic in Algorithm~\ref{alg:pair-dml} to this conditional limit.
For any threshold $t$ determined before drawing the multipliers, define
\[
 F_n^*(t)={\Pr}^*(d^*\le t),\qquad
 \widehat F_{n,B}(t)=\frac1B\sum_{b=1}^B\1\{d^{*(b)}\le t\}.
\]
The $B$ draws are conditionally independent, so
\[
 \E^*\!\left[\{\widehat F_{n,B}(t)-F_n^*(t)\}^2\right]
 =\frac{F_n^*(t)\{1-F_n^*(t)\}}{B}\le\frac1{4B}.
\]
Consequently, $\widehat F_{n,B}(t)-F_n^*(t)=o_p(1)$ as $B\to\infty$.
Under $H_0$, for each fixed $x$, the preceding conditional limit implies
\[
 \widehat F_{n,B}(\tilde d+x/\sqrt n)\xrightarrow{p}\Phi(x/\sigma_d),
\]
where $\Phi$ is the standard normal distribution function.
Let $c_\alpha=\sigma_d\Phi^{-1}(\alpha)$ and $j_B=\lfloor\alpha B\rfloor$.
For any $\varepsilon>0$, set $t_\pm=\tilde d+(c_\alpha\pm\varepsilon)/\sqrt n$.
Since $j_B/B\to\alpha$ and $\Phi$ is strictly increasing, with probability tending to one,
\[
 \widehat F_{n,B}(t_-)<j_B/B\le\widehat F_{n,B}(t_+).
\]
Thus the $j_B$th order statistic satisfies $t_-<\widehat q_{\alpha,B}\le t_+$ on this event, proving that
\[
 C_{n,B}=\sqrt n(\widehat q_{\alpha,B}-\tilde d)
 \xrightarrow{p}c_\alpha<0,
\]
where the sign follows from $0<\alpha<1/2$ and $\sigma_d>0$.

Following the argument in the proof of \citet[Theorem~2]{dette2018}, we distinguish the two cases of the bootstrap fit.
With probability tending to one, $\widehat q_{\alpha,B}<\tilde d$.
On this event, if $\widehat d\ge d_0$, then $\tilde d=\widehat d$ and the test cannot reject.
If $\widehat d<d_0$, then $\tilde d=d_0$ and rejection is equivalent to $\sqrt n(\widehat d-d_0)<C_{n,B}$.
Since this inequality also fails when $\widehat d\ge d_0$ and $C_{n,B}<0$, we obtain
\[
 \Pr(\widehat d<\widehat q_{\alpha,B})
 =\Pr\{\sqrt n(\widehat d-d_0)<C_{n,B}\}+o(1).
\]
For $d>d_0$, the probability of using the unrestricted fit tends to one, so the rejection probability tends to zero.
For $d=d_0$, Theorem~\ref{thm:eq-convergence} gives $\sqrt n(\widehat d-d_0)\xrightarrow{d}N(0,\sigma_d^2)$.
Since $C_{n,B}$ converges in probability to a constant, Slutsky's theorem yields
\[
 \Pr(\widehat d<\widehat q_{\alpha,B})\longrightarrow
 \Phi(c_\alpha/\sigma_d)=\alpha.
\]

Finally, suppose $d<d_0$, including $d=0$.
Then $\Pr(\widehat d<d_0)\to1$ and $\tilde d=d_0$ with probability tending to one.
On this case, $\lambda_{\min}(\widehat M)\|\tilde v\|^2\le\tilde v^\top\widehat M\tilde v=d_0^2$.
Since $\widehat M\xrightarrow{p}M$ and $M$ is positive definite, $\tilde v=O_p(1)$.
Lemma~\ref{thm:eq-boot-joint} gives $v^*-\tilde v=o_{p^*}(1)$ and $M^*-\widehat M=o_{p^*}(1)$.
Expanding the squared distances now gives
\[
 (d^*)^2-\tilde d^2
 =(v^*-\tilde v)^\top\widehat M(v^*+\tilde v)
   +(v^*)^\top(M^*-\widehat M)v^*=o_{p^*}(1).
\]
As $d^*+\tilde d\ge d_0>0$, we have $d^*-d_0=o_{p^*}(1)$.
For every $\varepsilon>0$, the same conditional variance bound for the empirical distribution function gives
\[
 \widehat F_{n,B}(d_0-\varepsilon)\xrightarrow{p}0,\qquad
 \widehat F_{n,B}(d_0+\varepsilon)\xrightarrow{p}1.
\]
The order statistic therefore satisfies $\widehat q_{\alpha,B}\xrightarrow{p}d_0$.
Since $\widehat d\xrightarrow{p}d<d_0$, the rejection probability tends to one.
\end{proof}

\begin{samepage}
For the target population in Remark~\ref{rem:target-population}, $Q=P_{X\mid R=r}$, so $M=Q_r$ and $\widehat M=S_r/n_r$.
Use this $\widehat M$ in both $\widehat d$ and the constraint in \eqref{eq:pop-center}.
In each draw, set $M^*=n_r^{-1}\sum_{i=1}^{n_r}\omega_{r,i}^*b_{r,i}b_{r,i}^\top$, using the same weights as in the region $r$ contribution to $v^*$.
The matrix terms in Lemmas~\ref{thm:eq-joint} and~\ref{thm:eq-boot-joint} then become
\[
 \begin{aligned}
 \sqrt n(\widehat M-M)
 &=\sqrt{\frac n{n_r}}\,\frac1{\sqrt{n_r}}\sum_{i=1}^{n_r} H_r(X_{r,i})
   \xrightarrow{d}\frac{V_r}{\sqrt{\lambda_r}},\\
 \sqrt n(M^*-\widehat M)
 &=\sqrt{\frac n{n_r}}\,V_r^*
   \xrightarrow{d^*}\frac{V_r}{\sqrt{\lambda_r}}.
 \end{aligned}
\]
Both regions still contribute to the coefficient difference, so its limit $G_v$ is unchanged and remains independent of $V_r$.
For $d>0$, the first term of \eqref{eq:pair-distance-var} uses $M=Q_r$, and the second becomes $\var_r[\{b(X)^\top v\}^2]/(4d^2\lambda_r)$.
The same argument for the bootstrap critical value gives the three rejection probabilities in Theorem~\ref{thm:eq-bootstrap}.
\end{samepage}

\end{document}